\documentclass[reprint, twocolumn, aps, prb, superscriptaddress]{revtex4-2}
\usepackage{graphicx,hyperref}
\expandafter\def\csname ver@pdflscape.sty\endcsname{}
\usepackage{pdfpages}
\hypersetup{breaklinks=true}
\usepackage{amsmath,amssymb,mathtools,mathrsfs}
\usepackage{graphicx}
\usepackage{bm,bbm,color}
\usepackage{fancyhdr}
\newcommand{\kk}{\bm{k}}

\newcommand{\RR}{\bm{R}}
\newcommand{\Cn}{C_{n\kk}}

\begin{document}

\title{\textit{Ab initio} calculations of the intrinsic anomalous Hall and Nernst conductivities for itinerant ferromagnets based on quasiparticle self-consistent \textit{GW} method}

\author{Harutaka Saito}
\altaffiliation[Present address: ]{Department of Physics, School of Science, Institute of Science Tokyo, 2-12-1 Ookayama, Meguro-ku, Tokyo 152-8551, Japan}
\affiliation{Division of Materials and Manufacturing Science, Graduate School of Engineering, The University of Osaka, 2-1 Yamadaoka, Suita, Osaka 565-0871, Japan}
\author{Takao Kotani}
\affiliation{AI for Materials Innovation Hub, Institute for Advanced Study, Kyoto University, Sakyo-ku, Kyoto 606-8501, Japan}
\author{Yoshio Miura}
\affiliation{Faculty of Electrical Engineering and Electronics, Kyoto Institute of Technology, Matsugasaki, Sakyo-ku, Kyoto 606-8585, Japan}
\affiliation{Research Center for Magnetic and Spintronic Materials, National Institute for Materials Science (NIMS), 1-2-1 Sengen, Tsukuba, Ibaraki 305-0047, Japan}
\author{Masao Obata}
\affiliation{Graduate School of Natural Science and Technology, Kanazawa University, Kanazawa, Ishikawa 920-1192, Japan}
\author{Kazunori Sato}
\affiliation{Division of Materials and Manufacturing Science, Graduate School of Engineering, The University of Osaka, 2-1 Yamadaoka, Suita, Osaka 565-0871, Japan}
\affiliation{Center for Spintronics Research Network (CSRN), The University of Osaka, 1-3 Machikaneyama, Toyonaka, Osaka 560-8531, Japan}
\affiliation{Spintronics Research Network Division, Institute for Open and Transdisciplinary Research Initiatives (OTRI), The University of Osaka, Toyonaka, Osaka 560-8531, Japan}

\begin{abstract}
The intrinsic anomalous Hall conductivity (AHC) and the anomalous Nernst conductivity (ANC) are determined by the Berry curvature of the occupied bands, and are therefore sensitive to the band topology near the Fermi level---the region that generalized gradient approximation (GGA) exchange--correlation functionals describe least reliably in itinerant ferromagnets.
Here we quantify the effect of electronic correlations on the intrinsic AHC and ANC by evaluating them on quasiparticle self-consistent \textit{GW} (QSGW) electronic structures and comparing systematically against the GGA results.
The Berry-curvature integral is carried out in a non-orthogonal basis of muffin-tin localized orbitals (MLOs), built from the muffin-tin orbital (MTO) part of the all-electron mixed basis of the ecalj package, which allows the AHC/ANC to be evaluated directly on a QSGW electronic structure.
For the elemental ferromagnets Fe, Co, and Ni, the QSGW renormalization of the $d$-band positions and exchange splitting redistributes the Berry curvature over the Brillouin zone, shifting the hot spots that dominate the integral and changing their weights; this changes both the AHC and the energy-resolved $\sigma_{xy}(E)$ relative to GGA, improving the agreement with experiment for Fe and Co.
For the D0$_3$ iron-based ferromagnets Fe$_3X$ ($X=$~Ga, Al, Ge, Si), QSGW increases the ANC of Fe$_3$Ga to nearly $5~\mathrm{A}\cdot\mathrm{m}^{-1}\cdot\mathrm{K}^{-1}$ around room temperature, in correspondence with the measured giant ANC that GGA underestimates, and likewise improves that of Fe$_3$Al.
Analysis of Fe$_3$Ga traces this to a QSGW-induced shift of the nodal-web spin--orbit gaps relative to $E_{\mathrm{F}}$ (while the main structure of the web is largely preserved) and a QSGW reshaping of the Fermi surface near $L$, where the Berry curvature concentrates in the spin--orbit gap between the band-28 and band-29 sheets.
\end{abstract}

\maketitle

\section{INTRODUCTION}\label{sec:intro}
The intrinsic anomalous Hall effect (AHE) is a direct manifestation of the Berry-phase geometry of Bloch electrons~\cite{KL1954,AHE_review,Xiao_RMP}: in the dissipationless limit, the anomalous Hall conductivity (AHC) $\sigma_{\alpha\beta}$ of a metallic ferromagnet is given by the Brillouin-zone (BZ) integral of the Berry curvature of the occupied states~\cite{AHE_review,Xiao_RMP,Vanderbilt_book}.
Its thermoelectric counterpart, the anomalous Nernst effect (ANE), is governed by the same curvature weighted by the entropy density~\cite{Xiao_ANE,AHE_review}, so that the intrinsic anomalous Nernst conductivity (ANC) is essentially the energy derivative of $\sigma_{\alpha\beta}(E)$ at $E_{\mathrm{F}}$.
Both responses underlie spintronic and spin-caloritronic applications, from magnetic sensing and memory readout to transverse thermoelectric conversion~\cite{SHE_review,Sakai_Fe3X}.
A reliable first-principles method for predicting these responses is therefore needed: one that is accurate without material-specific adjustment and applicable systematically across many compounds, as in high-throughput calculations.

Because the Berry curvature is sharply peaked at avoided band crossings and near-degenerate ``hot spots,'' converging the BZ integral demands $k$-meshes far denser than a self-consistent calculation can afford~\cite{AHC_Fe,AHC_Wang}.
The standard approach is to interpolate the Hamiltonian in maximally localized Wannier functions (MLWFs)~\cite{Marzari_FD,Souza_disentangle,Marzari_RMP}, in which the velocity and Berry curvature can be evaluated analytically on an arbitrarily fine mesh~\cite{AHC_Wang}.
This strategy is now standard, implemented in Wannier90~\cite{Wannier90} and WannierBerri~\cite{WannierBerri} and extended to the anomalous Nernst~\cite{WannierBerri}, spin Hall~\cite{SHC_Wannier}, and orbital Hall~\cite{Go_OHE_Wannier} conductivities.
For entangled metallic bands, however, the iterative maximal localization requires disentanglement~\cite{Souza_disentangle,Miyake_disent} with material- and model-dependent energy windows and a choice of initial projections~\cite{Freimuth_FLAPW}, so that the Wannier Hamiltonian depends on these settings and the approach is ill-suited to high-throughput calculations.
Maximal localization also does not in general preserve the site symmetry, whose restoration requires additional constraints~\cite{Sakuma_SAWF,Koretsune_symWannier}.

Other localized bases avoid iterative localization by projecting onto fixed atomic or pseudo-atomic orbitals~\cite{PAOFLOW}.
In the non-orthogonal pseudo-atomic-orbital basis of OpenMX~\cite{Ozaki_PAO}, Lee, Ozaki, and co-workers evaluated the AHC of BCC Fe from velocity matrix elements including the overlap-derivative correction~\cite{Lee_OpenMX}, and Sawahata \textit{et al.}~\cite{AHC_Ishii} computed the AHC and ANC from a local (finite-difference) Berry phase on a discretized $k$-mesh~\cite{FHS}, without explicit velocity matrix elements.

These workflows are, however, almost always built on local-density or generalized-gradient approximation (LDA/GGA) Hamiltonians, which systematically misdescribe the $d$-band position, bandwidth, and exchange splitting of itinerant $3d$ ferromagnets~\cite{Fe_AHC_GW}.
The electronic-structure treatment can be decisive: for Ni an on-site Coulomb $U$ is needed to reconcile the computed AHC with experiment~\cite{FuhGuo}, and for the altermagnetic semiconductor MnTe, whose ground electronic structure is poorly reproduced by LDA/GGA, a reliable AHC requires non-local electronic correlations beyond density-functional theory~\cite{Gonzalez_MnTe,Kluczyk_MnTe}.
Yet a systematic comparison of GGA and correlated Berry-curvature transport across materials remains scarce.

In this work, we quantify the electronic-correlation effect on the intrinsic AHC and ANC by computing them on quasiparticle self-consistent \textit{GW} (QSGW)~\cite{vS_QSGW,QSGW} electronic structures and comparing directly with GGA.
Unlike LSDA+$U$ or dynamical mean-field theory~\cite{Kodderitzsch_corr}, which usually require a semi-empirical Hubbard parameter, QSGW yields a parameter-free, starting-point-independent quasiparticle band structure with a non-local self-energy.
We carry out the BZ integral in the muffin-tin localized orbital (MLO) basis of the all-electron mixed-basis (PMT) code ecalj~\cite{ecalj,ecalj_GPU,PMT}, obtained by a single-pass, Fermi-distribution-weighted projection of the PMT Hamiltonian onto a chosen set of muffin-tin orbitals (MTOs).
The only material-specific input is the list of target orbitals on each site, with no initial projections or disentanglement windows to tune, and the MLOs retain the site symmetry of the original MTOs. 
This comes at the cost of non-orthogonality, through which the overlap matrix enters every inner product and the velocity acquires an overlap-derivative term~\cite{Pulay,Lee_OpenMX}.
Combined with QSGW, the MLO basis yields a Berry-curvature workflow free of material-specific adjustable parameters at both the electronic-structure and the interpolation levels.

As a demanding test, we focus on the D0$_3$-ordered ferromagnets Fe$_3X$ ($X=$~Ga, Al, Ge, Si), low-cost, earth-abundant materials for Berry-curvature transport.
Fe$_3$Ga and Fe$_3$Al exhibit a giant room-temperature ANE, an order of magnitude above conventional ferromagnets, and a large intrinsic AHC~\cite{Sakai_Fe3X}, which persist in polycrystalline Fe$_3$Ga$_{1-x}$Al$_x$~\cite{Wang_polyANE}; both arise from a dense topological ``nodal web'' of gapped band crossings that places a steep $\sigma_{xy}(E)$ at $E_{\mathrm{F}}$~\cite{Sakai_Fe3X,Stejskal_Fe3Ga}.
Since the response is set by the position of $E_{\mathrm{F}}$ relative to the nodal web~\cite{Sakai_Fe3X,Stejskal_Fe3Ga,Nakayama_FeGa}, a reliable prediction requires the nodal energies to within a few tens of meV, precisely the scale on which the exchange--correlation treatment matters; indeed, GGA-based calculations fall short of the measured ANC of Fe$_3$Ga~\cite{Sakai_Fe3X,Stejskal_Fe3Ga}.
To see the chemical trends across a series, we include Fe$_3$Ge and Fe$_3$Si, which have one more valence electron than Fe$_3$Ga and Fe$_3$Al.

We show that, in both the elemental ferromagnets Fe, Co, and Ni and the Fe$_3X$ compounds, QSGW relocates the Berry-curvature hot spots relative to GGA, shifting the AHC and the slope of $\sigma_{xy}(E)$ that controls the ANC and in several cases improving the agreement with experiment, which indicates that QSGW combined with the MLO basis constitutes a reliable, parameter-free method for predicting Berry-curvature transport properties.

\section{THEORY AND METHOD}\label{sec:theory}

\subsection{Intrinsic anomalous Hall and Nernst conductivities}\label{subsec:ahc}
For a Bloch Hamiltonian $H_{\kk}$ with cell-periodic eigenstates $|u_{n\kk}\rangle$ of band index $n$ and eigenvalues $\varepsilon_{n\kk}$, the intrinsic AHC is~\cite{KL1954,AHC_Fe,AHC_Wang,Xiao_RMP,Vanderbilt_book}
\begin{align}
	\sigma_{\alpha\beta} = -\frac{e^2}{\hbar} \sum_n \int_{\mathrm{BZ}} \frac{d\kk}{(2\pi)^3}\, f_{n\kk}\, \Omega^{\alpha\beta}_{n\kk}, \label{eq:ahc_def}
\end{align}
where $e$ is the elementary charge, $\hbar$ the reduced Planck constant, and $\alpha,\beta\in\{x,y,z\}$ the Cartesian directions. The occupation $f_{n\kk}=\{\exp[(\varepsilon_{n\kk}-\mu)/(k_{\mathrm{B}}T)]+1\}^{-1}$ is the Fermi--Dirac distribution at chemical potential $\mu$ and temperature $T$ ($k_{\mathrm{B}}$ the Boltzmann constant), and the band-resolved Berry curvature is
\begin{align}
	\Omega^{\alpha\beta}_{n\kk} = -2\hbar^2\,\mathrm{Im} \sum_{m\neq n} \frac{\langle u_{n\kk}|v_\alpha|u_{m\kk}\rangle \langle u_{m\kk}|v_\beta|u_{n\kk}\rangle}{(\varepsilon_{n\kk}-\varepsilon_{m\kk})^2}, \label{eq:berry_curv_def}
\end{align}
where the sum runs over all other bands $m$, and $v_\alpha$ is the velocity operator,
\begin{align}
	\bm{v} = \frac{i}{\hbar}\,[\hat{H},\bm{r}], \qquad
	e^{-i\kk\cdot\bm{r}}\,\bm{v}\,e^{i\kk\cdot\bm{r}} = \frac{1}{\hbar}\frac{\partial H_{\kk}}{\partial \kk}, \label{eq:vel_def}
\end{align}
with $H_{\kk}=e^{-i\kk\cdot\bm{r}}\hat{H}e^{i\kk\cdot\bm{r}}$ the Bloch Hamiltonian acting on $|u_{n\kk}\rangle$.
Equations~(\ref{eq:ahc_def})--(\ref{eq:berry_curv_def}) follow from the Kubo linear response of the current $\bm{j}=-e\bm{v}$ to a uniform field in the dissipationless DC limit~\cite{Mahan,Allen_Kubo}; with Eq.~(\ref{eq:vel_def}) and $\langle u_{n\kk}|\partial_\alpha H_{\kk}|u_{m\kk}\rangle=(\varepsilon_{m\kk}-\varepsilon_{n\kk})\langle u_{n\kk}|\partial_\alpha u_{m\kk}\rangle$ ($m\neq n$), Eq.~(\ref{eq:berry_curv_def}) is identical to the geometric curvature $\Omega^{\alpha\beta}_{n\kk}=i\big(\langle\partial_\alpha u_{n\kk}|\partial_\beta u_{n\kk}\rangle-\langle\partial_\beta u_{n\kk}|\partial_\alpha u_{n\kk}\rangle\big)$.

The intrinsic ANC is the Berry-curvature part of the transverse thermoelectric tensor $\alpha_{\alpha\beta}$, obtained from the same curvature weighted by the entropy density~\cite{Xiao_ANE}:
\begin{align}
	\alpha_{\alpha\beta} = &\frac{e}{\hbar T}\sum_n\!\int_{\mathrm{BZ}}\!\frac{d\kk}{(2\pi)^3}\,\Omega^{\alpha\beta}_{n\kk}\Big[(\varepsilon_{n\kk}-\mu)f_{n\kk} \nonumber \\
	&+ k_{\mathrm{B}} T\ln\!\big(1+e^{-(\varepsilon_{n\kk}-\mu)/(k_{\mathrm{B}} T)}\big)\Big]. \label{eq:anc_def}
\end{align}
Equivalently, $\alpha_{\alpha\beta}$ is an energy convolution of $\sigma_{\alpha\beta}(E)$, the AHC of Eq.~(\ref{eq:ahc_def}) evaluated as a function of the chemical potential:
\begin{align}
	\alpha_{\alpha\beta} = -\frac{1}{eT}\int dE\,(E-\mu)\left(-\frac{\partial f}{\partial E}\right)\sigma_{\alpha\beta}(E). \label{eq:anc_conv}
\end{align}
Here $f(E)=\{\exp[(E-\mu)/(k_{\mathrm{B}}T)]+1\}^{-1}$ is the Fermi--Dirac distribution of Eq.~(\ref{eq:ahc_def}) as a function of the continuous energy $E$, so that $f_{n\kk}=f(\varepsilon_{n\kk})$.

In the low-temperature limit, referred to as the Mott limit, Eq.~(\ref{eq:anc_conv}) reduces to the energy slope of the AHC at the Fermi level,
\begin{align}
	\alpha_{\alpha\beta} = -\frac{\pi^2 k_{\mathrm{B}}^2 T}{3e}\left.\frac{d\sigma_{\alpha\beta}(E)}{dE}\right|_{E=E_{\mathrm{F}}}. \label{eq:mott}
\end{align}
Equation~(\ref{eq:mott}) makes explicit why the ANC is even more sensitive to the electronic structure than the AHC: it samples the derivative of $\sigma_{\alpha\beta}(E)$, so a rigid shift of the hot spots that barely changes $\sigma_{\alpha\beta}(E_{\mathrm{F}})$ can change its slope, and hence the ANC, substantially.

\subsection{Quasiparticle self-consistent \textit{GW} method}\label{subsec:qsgw}
The quantities entering Eqs.~(\ref{eq:berry_curv_def})--(\ref{eq:anc_conv})---eigenstates, energies, and velocity matrix elements---inherit their accuracy from the level of theory of the underlying electronic structure.
We obtain the electronic structure from the QSGW method~\cite{vS_QSGW,QSGW,Takano_ML}. 
Its one-body Hamiltonian is (in Hartree atomic units, $\hbar=m_e=e=1$, used for the electronic-structure equations of this subsection; the transport coefficients elsewhere carry $\hbar$ and $e$ explicitly)
\begin{align}
	\hat{\mathcal{H}}_0(\bm{r},\bm{r}') = -\frac{\nabla^2}{2} + V_{\mathrm{ext}} + V_{\mathrm{H}} + V_{\mathrm{xc}}(\bm{r},\bm{r}')
\end{align}
with external potential $V_{\mathrm{ext}}$, Hartree potential $V_{\mathrm{H}}$, and the static non-local exchange--correlation potential $V_{\mathrm{xc}}(\bm{r},\bm{r}')$. QSGW replaces $V_{\mathrm{xc}}$ by the optimal static, Hermitian, non-local potential built from the \textit{GW} self-energy $\Sigma=iGW$ ($G$ the one-particle Green's function, $W$ the dynamically screened Coulomb interaction),
\begin{align}
	V_{\mathrm{xc}}^{\mathrm{QSGW}} = \frac{1}{2}\sum_{ij} |\psi_i\rangle \big\{ \mathrm{Re}[\Sigma(\varepsilon_i)]_{ij} + \mathrm{Re}[\Sigma(\varepsilon_j)]_{ij} \big\} \langle\psi_j|, \label{eq:qsgw_vxc}
\end{align}
iterated to self-consistency, with $\{\varepsilon_i \}$ and $\{|\psi_i\rangle\}$ the eigenvalues and eigenstates of $\hat{\mathcal{H}}_0$.
The resulting Hamiltonian is static and Hermitian, so it yields a well-defined band structure and generalized eigenproblem exactly as a Kohn--Sham Hamiltonian would, while incorporating the screened-exchange and correlation effects beyond GGA.
By default, we employ Eq.~(\ref{eq:qsgw_vxc}), without any admixture of the GGA exchange--correlation potential.
However, pure QSGW systematically underestimates the dielectric screening, which can affect the exchange splitting of 3$d$ orbitals in transition metals.
To check the robustness of our results for Ni, Fe$_3$Ga, and Fe$_3$Al, we also use the QSGW80, in which the QSGW exchange--correlation potential is mixed with $20\%$ of the GGA one ($80\%$ QSGW $+$ $20\%$ GGA)~\cite{QSGW80}. 
This empirically compensates the underestimated screening of pure QSGW, mimicking the electron--hole ladder [Bethe--Salpeter equation (BSE)] corrections to $W$~\cite{Cunningham_QSGWhat} that increase the screening, and thereby reduces the exchange splitting and the spin moment.

\subsection{Anomalous Hall conductivity formula in the non-orthogonal MLO basis}\label{subsec:mlo}
The MLO basis $\{|F^{\mathrm{MLO}}_{m\kk}\rangle\}$ is obtained by a Fermi-distribution-weighted projection of a user-chosen subset of the MTOs out of the full PMT [augmented-plane-wave (APW) $\oplus$ MTO] Hilbert space~\cite{PMT}; the procedure that builds the localized real-space Hamiltonian is given in Appendix~\ref{app:mlo}. We use the raw MLOs without the L\"owdin orthonormalization that is the default in ecalj.
Its real-space Hamiltonian and overlap, $H^{\RR}_{ij}=\langle\bm{0}i|\hat H|\RR j\rangle$ and $S^{\RR}_{ij}=\langle\bm{0}i|\RR j\rangle$, between orbital $i$ at $\bm{\tau}_i$ and orbital $j$ at $\RR+\bm{\tau}_j$, are Bloch-summed with the phase referred to the bond vector $\bm{d}^{\RR}_{ij}=\RR+\bm{\tau}_j-\bm{\tau}_i$,
\begin{align}
	(H_{\kk})_{ij} = \sum_{\RR} H^{\RR}_{ij}\, e^{i2\pi\kk\cdot\bm{d}^{\RR}_{ij}}, \quad
	(S_{\kk})_{ij} = \sum_{\RR} S^{\RR}_{ij}\, e^{i2\pi\kk\cdot\bm{d}^{\RR}_{ij}}, \label{eq:bloch_sum}
\end{align}
with $\kk$ in units of $2\pi/a$ and $\RR$, $\bm{\tau}$ in units of $a$.
Because the MLOs on neighboring sites overlap, the Bloch eigenstates obey the generalized eigenproblem
\begin{align}
	H_{\kk} \Cn = \varepsilon_{n\kk} S_{\kk} \Cn, \qquad C^\dagger_{m\kk} S_{\kk} \Cn = \delta_{mn}. \label{eq:pmt_gevp}
\end{align}
The velocity matrix of Eq.~(\ref{eq:vel_def}) in this basis contains, besides $\partial_\alpha H_{\kk}$ and $\partial_\alpha S_{\kk}$ ($\partial_\alpha=\partial/\partial k_\alpha$), the matrix of the position operator between MLOs (SM, Sec.~S1~\cite{suppl}).
We approximate the latter by the midpoint of the two orbital centers, $\langle \bm{0}i|\bm{r}|\RR j\rangle\simeq\frac{1}{2}(\bm{\tau}_i+\RR+\bm{\tau}_j)\,S^{\RR}_{ij}$, i.e., we neglect the intra-atomic dipole matrix elements, as in standard tight-binding schemes~\cite{Lee_OpenMX}.
With the phase convention of Eq.~(\ref{eq:bloch_sum}), this gives the symmetric velocity
\begin{align}
	v^{nm}_{\alpha\kk} = \frac{1}{\hbar} C^\dagger_{n\kk}\!\left[\partial_\alpha H_{\kk} - \cfrac{1}{2}\left( \varepsilon_{n\kk} + \varepsilon_{m\kk} \right)\,\partial_\alpha S_{\kk}\right] C_{m\kk}, \label{eq:vel_sym}
\end{align}
which is Hermitian and includes the non-local QSGW potential and the SOC through $H^{\RR}_{ij}$.
The Berry curvature,
\begin{align}
	\Omega^{\alpha\beta}_{n\kk} = -2\hbar^2\,\mathrm{Im}\sum_{m\neq n}\frac{v^{nm}_{\alpha\kk}\, v^{mn}_{\beta\kk}}{(\varepsilon_{n\kk}-\varepsilon_{m\kk})^2}, \label{eq:berry_curv_nonortho}
\end{align}
is gauge invariant; Eqs.~(\ref{eq:vel_sym}) and (\ref{eq:berry_curv_nonortho}) correspond to the tight-binding AHC formulation of Lee and co-workers for non-orthogonal atomic orbitals~\cite{Lee_OpenMX}.
The working formula implemented in the code is
\begin{align}
	\sigma_{\alpha\beta} = -\frac{e^2}{\hbar V}\sum_{\kk} w_{\kk} \!\!\sum_{\substack{n\in\mathrm{occ}\\ m\in\mathrm{unocc}}}\!\! \frac{-2\hbar^2\,\mathrm{Im}\!\left[v^{nm}_{\alpha\kk} v^{mn}_{\beta\kk}\right]}{(\varepsilon_n-\varepsilon_m)^2+\eta^2}, \label{eq:ahc_impl}
\end{align}
where $V$ is the cell volume, $w_{\kk}$ the symmetry-reduced $k$-point weight, and $\eta$ a Lorentzian regularization of the Berry-curvature pole; the inner sum runs over occupied ($n$) and unoccupied ($m$) states.
The energy-resolved $\sigma_{\alpha\beta}(E)$ follows by shifting the chemical potential, and the ANC via Eq.~(\ref{eq:anc_conv}).
The velocity matrices are evaluated by analytic differentiation of Eq.~(\ref{eq:bloch_sum}); three additional velocity back-ends (finite-difference velocity, Marzari--Vanderbilt shell-FD~\cite{Marzari_FD}, and the Fukui--Hatsugai--Suzuki Wilson loop~\cite{FHS}) serve as internal cross-checks and are described, along with the $k$-mesh convergence and literature benchmarks, in Secs.~S3--S5~\cite{suppl}.

\begin{figure}[tbp]
	\centering
	\includegraphics[width=0.46\textwidth]{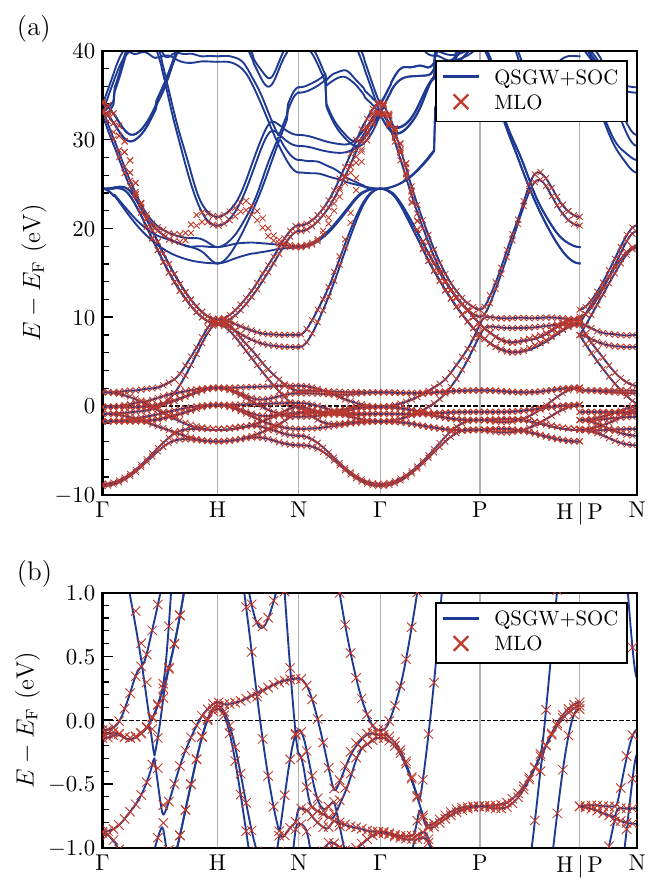}
	\caption{The MLO-interpolated bands for BCC Fe (red crosses), superimposed on the full PMT all-electron band structure with spin--orbit coupling (QSGW+SOC, blue lines). (a)~Wide energy window from $-10$ to $40$~eV. (b)~Zoom near $E_{\mathrm{F}}$ from $-1.0$ to $1.0$~eV, showing that the flat $d$-derived bands and the avoided crossings that generate the Berry curvature are reproduced with meV-scale fidelity.}
	\label{fig:Fe_MLO}
\end{figure}

Before computing the Berry-curvature observables, we verify that the MLO model faithfully reproduces the all-electron electronic structure.
Figure~\ref{fig:Fe_MLO} compares the MLO-interpolated bands obtained by diagonalizing the Bloch-summed Hamiltonian in Eq.~(\ref{eq:bloch_sum}) (red crosses) with the full PMT band structure computed with spin--orbit coupling (SOC), i.e.\ the QSGW$+$SOC bands (blue lines) for BCC Fe, over a wide energy window in panel~(a) and zoomed in around $E_{\mathrm{F}}$ in panel~(b).
The interpolation is essentially exact over the window relevant to transport, the only large deviations being high-lying free-electron-like states ($\gtrsim15$~eV) outside the muffin-tin subspace.
At these high energies, the MLO bands are smoothly connected without ringing or spurious band crossings (Appendix~\ref{app:mlo}).

\subsection{Computational details}\label{subsec:comp}
All calculations were performed with the ecalj package~\cite{ecalj,ecalj_GPU} using the experimental crystal structures.
For the elemental ferromagnets, we used the experimental lattice constants $a=2.867$~\AA{} for BCC Fe, $a=2.507$~\AA{} and $c=4.069$~\AA{} for HCP Co, and $a=3.524$~\AA{} for FCC Ni.
For the D0$_3$ Fe$_3X$ ferromagnets (space group Fm$\bar{3}$m), we adopted the experimental lattice constants $a=5.800$, $5.790$, $5.760$, and $5.650$~\AA{} for $X=$~Ga, Al, Ge, and Si, respectively~\cite{Sakai_Fe3X,Li_Fe3Ge,Wang_Fe3Si}.
The GGA calculations used the Perdew--Burke--Ernzerhof (PBE) exchange--correlation functional~\cite{PBE}, and the QSGW self-consistency was carried out starting from the GGA electronic structure, both in the scalar-relativistic approximation.
The SOC, including its spin-off-diagonal components, was subsequently incorporated by a second-variational, non-self-consistent treatment on top of the converged (GGA or QSGW) Hamiltonian.
The AHC and ANC depend on the magnetization direction; for all systems we take $\bm{M}\parallel[001]$ (equivalently $[0001]$ for HCP Co).

For BCC Fe and FCC Ni, the self-consistent-field (SCF) cycle used a $16\times16\times16$ $k$-mesh, while the \textit{GW} self-energy and the MLO construction used $12\times12\times12$.
For HCP Co, the SCF mesh was $16\times16\times10$, with $12\times12\times8$ for the self-energy and the MLO construction.
For the D0$_3$ Fe$_3X$ ferromagnets, the SCF cycle used a $24\times24\times24$ mesh, with $10\times10\times10$ for the \textit{GW} self-energy and the MLO construction.
For all systems, the MLO models were built from the $s$, $p$, and $d$ MTOs on every atomic site (nine orbitals per atom per spin channel; $36$ per spin for the four-atom D0$_3$ cell). The weight function of Eq.~(\ref{eq:mlo_fermi}) used $w=0.2$~Ry and $\Delta=0$~Ry.

The intrinsic AHC and its energy-resolved form $\sigma_{xy}(E)$ were evaluated from the MLO Hamiltonian on a dense Berry-curvature $k$-mesh: $500\times500\times500$ for BCC Fe and FCC Ni, $480\times480\times360$ for HCP Co, and $400\times400\times400$ for the Fe$_3X$ compounds, with a Lorentzian broadening $\eta=5$~meV for the elemental metals and $\eta=1$~meV for Fe$_3X$ in Eq.~(\ref{eq:ahc_impl}).
The energy-resolved $\sigma_{xy}(E)$ was obtained within the rigid-band approximation on the same $k$-mesh, by scanning the chemical potential over $E-E_{\mathrm{F}}\in[-0.4,0.4]$~eV in $2$~meV steps at fixed Hamiltonian.
To evaluate the temperature dependence of the ANC, for which the thermal window $-\partial f/\partial E$ in Eq.~(\ref{eq:anc_conv}) extends beyond this range at high $T$, we additionally scanned $E-E_{\mathrm{F}}\in[-1.5,1.5]$~eV in $5$~meV steps and combined the two data sets.

\section{RESULTS AND DISCUSSION}\label{sec:results}

\subsection{Anomalous Hall and Nernst conductivities of Fe, Co, and Ni}\label{subsec:3d}
The Berry curvature of an itinerant ferromagnet is dominated by a small number of spin--orbit-split hot spots: the integrand of Eq.~(\ref{eq:berry_curv_def}) is essentially zero over most of the BZ but is enhanced by orders of magnitude at the avoided crossings where bands nearly touch near $E_{\mathrm{F}}$.
The net AHC is the small residual of these large contributions of opposite sign, so a small change in the energy of a hot spot (such as the shift produced by the exchange--correlation treatment) changes $\sigma_{xy}$ disproportionately, even when the underlying bands barely move.

\begin{figure*}[tbp]
	\centering
	\includegraphics[width=0.88\textwidth]{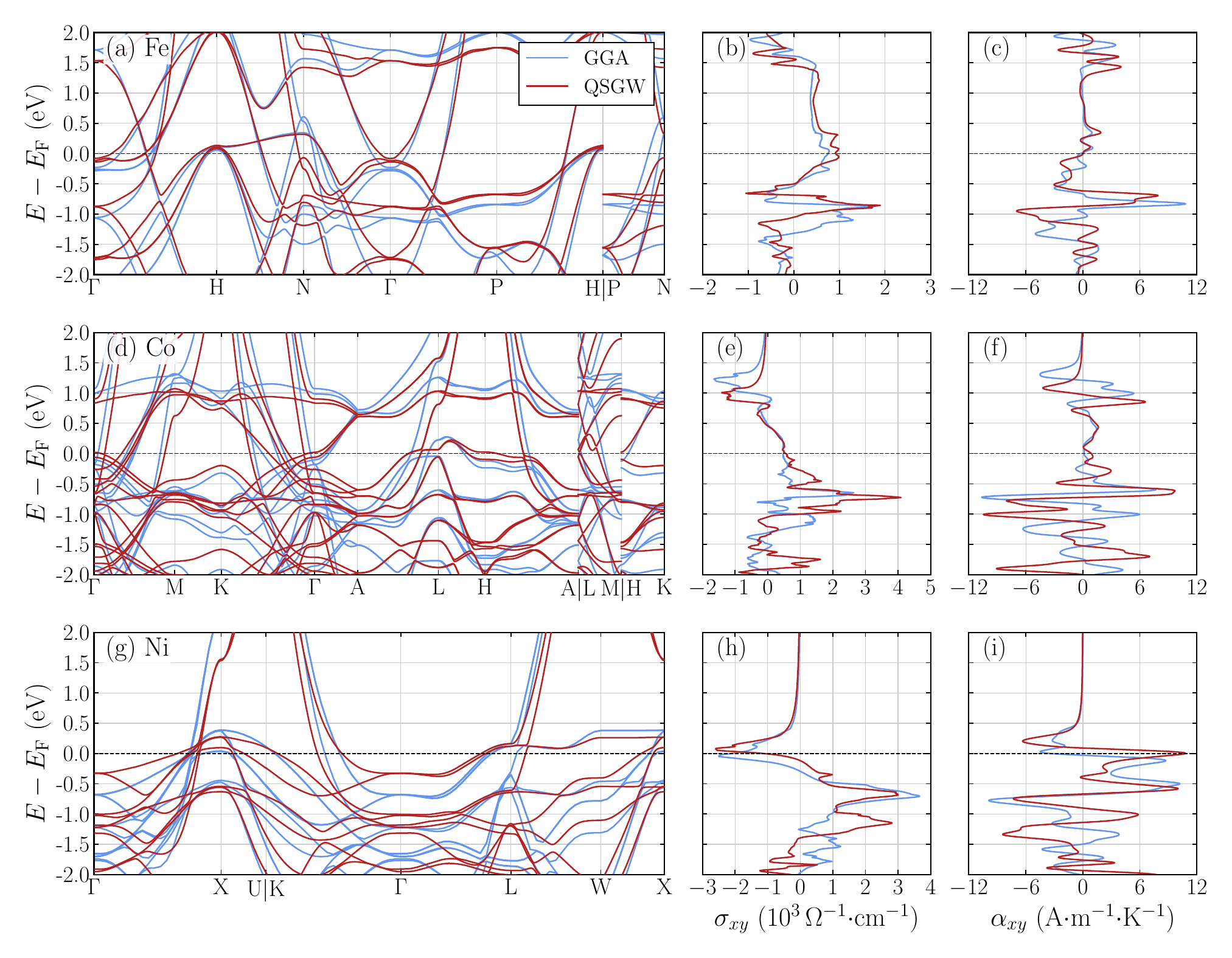}
	\caption{Electronic-correlation effect on the anomalous Hall and Nernst responses of the elemental ferromagnets: (a)--(c)~BCC Fe, (d)--(f)~HCP Co, and (g)--(i)~FCC Ni, computed from the MLO Hamiltonian built on GGA (blue) and on QSGW (red). Left column [(a),(d),(g)]: band structure along the high-symmetry $k$-path. Middle column [(b),(e),(h)]: the energy-resolved AHC $\sigma_{xy}(E)$ (in $10^3~\Omega^{-1}\cdot\mathrm{cm}^{-1}$). Right column [(c),(f),(i)]: the energy-resolved ANC $\alpha_{xy}(E)$ at $T=300$~K (in $\mathrm{A}\cdot\mathrm{m}^{-1}\cdot\mathrm{K}^{-1}$), obtained from $\sigma_{xy}(E)$ via Eq.~(\ref{eq:anc_conv}). The horizontal dashed line marks $E_{\mathrm{F}}$.}
	\label{fig:FeCoNi}
\end{figure*}

Figure~\ref{fig:FeCoNi} compares, for the three elemental ferromagnets BCC Fe [(a)--(c)], HCP Co [(d)--(f)], and FCC Ni [(g)--(i)], the band structure [left column, (a),(d),(g)], the energy-resolved AHC $\sigma_{xy}(E)$ [middle column, (b),(e),(h)], and the energy-resolved ANC $\alpha_{xy}(E)$ at $T=300$~K [right column, (c),(f),(i)] obtained from the MLO Hamiltonian built on GGA (blue) and on QSGW (red).
In every case, the two band structures are qualitatively similar, but QSGW shifts and narrows the occupied $d$ bands and enlarges the exchange splitting relative to GGA.
The effect is most pronounced for the flat $d$-derived bands within $\sim1$~eV of $E_{\mathrm{F}}$ that supply the Berry-curvature hot spots.
For BCC Fe, for instance, the band that peaks at the $N$ point about $0.6$~eV above $E_{\mathrm{F}}$ in GGA is pushed just below $E_{\mathrm{F}}$ in QSGW [Fig.~\ref{fig:FeCoNi}(a)], and in all three metals the dispersion, i.e.\ the effective mass, of several other bands near $E_{\mathrm{F}}$ changes appreciably.
These band changes produce much larger differences in $\sigma_{xy}(E)$ and $\alpha_{xy}(E)$ as shown in Fig.~\ref{fig:FeCoNi}.
Momentum-resolved $\Omega_{xy}(\kk)$ maps (Fig.~S6~\cite{suppl}) show that the curvature is concentrated along the spin--orbit-gapped near-degeneracies, most clearly in Fe and Ni, and that QSGW shifts these features in $\kk$ and changes their intensity.

\begin{table}[tbp]
	\caption{Spin magnetic moment $m_s$ (per atom, in $\mu_{\mathrm{B}}$), intrinsic AHC $\sigma_{xy}(E_{\mathrm{F}})$ (in $\Omega^{-1}\cdot\mathrm{cm}^{-1}$), and ANC $\alpha_{xy}$ at $T=300$~K (in $\mathrm{A}\cdot\mathrm{m}^{-1}\cdot\mathrm{K}^{-1}$) of Fe, Co, and Ni by GGA and QSGW, compared with previous first-principles calculations and experiment (experimental moments are the saturation moments~\cite{LB_moments}). For FCC Ni, we additionally list the QSGW80 (Sec.~\ref{subsec:qsgw}). Each theoretical row is labeled with its source reference.}
	\label{tab:3d}
	\centering
	\renewcommand{\arraystretch}{1.25}
	\setlength{\tabcolsep}{4pt}
	\begin{tabular}{llrrr}
	\hline\hline
	System & Method & $m_s$ & $\sigma_{xy}$ & $\alpha_{xy}$ \\ \hline
	BCC Fe & GGA        & $2.23$ & $756$ & $-0.26$ \\
	       & QSGW       & $2.24$ & $928$ & $0.02$ \\
		   & Theory~\cite{AHC_Ishii} & --- & $788$ & $-0.2$ \\
		   & Theory~\cite{Weischenberg_ANE} & --- & $765$ & $0.0$ \\
	       & Expt.~\cite{Dheer,Nakayama_FeGa} & $2.22$ & $1032$ & $0.14$ \\
	HCP Co & GGA        & $1.60$ & $490$  & $0.10$ \\
	       & QSGW       & $1.76$ & $552$  & $0.89$ \\
	       & Theory~\cite{Weischenberg_ANE} & --- & $477$ & $-0.1$ \\
	       & Expt.~\cite{Volkenshtein_Co} & $1.72$ & $813$ & --- \\
	FCC Ni & GGA        & $0.61$ & $-2082$ & $-3.49$ \\
	       & QSGW       & $0.80$ & $-1127$ & $10.78$ \\
	       & QSGW80     & $0.78$ & $-1568$ & $9.76$ \\
	       & Theory~\cite{Weischenberg_ANE} & --- & $-1110$ & $0.4$ \\
	       & Expt.~\cite{Lavine_Ni} & $0.61$ & $-646$ & --- \\
		   & Expt.~\cite{Ye_Ni_AHC} & --- & $-1100$ & --- \\
	\hline\hline
	\end{tabular}
\end{table}

Table~\ref{tab:3d} shows the AHC and the ANC of BCC Fe, HCP Co, and FCC Ni at the GGA and QSGW levels, together with the available experimental values.
Across the series, QSGW changes the intrinsic AHC relative to GGA; for BCC Fe and HCP Co, this improves the agreement with experiment.
For BCC Fe, the GGA value ($756~\Omega^{-1}\cdot\mathrm{cm}^{-1}$) agrees with earlier first-principles calculations ($750$--$788~\Omega^{-1}\cdot\mathrm{cm}^{-1}$)~\cite{AHC_Fe,AHC_Wang,Lee_OpenMX,AHC_Ishii,Weischenberg_ANE,Weischenberg}, validating the MLO implementation; QSGW raises it to $928~\Omega^{-1}\cdot\mathrm{cm}^{-1}$, closer to the experimental value $1032~\Omega^{-1}\cdot\mathrm{cm}^{-1}$~\cite{Dheer}, in line with the increase to $845~\Omega^{-1}\cdot\mathrm{cm}^{-1}$ obtained for Fe from an independent \textit{GW} calculation~\cite{Fe_AHC_GW}.
For HCP Co, QSGW likewise raises the AHC ($490\to552~\Omega^{-1}\cdot\mathrm{cm}^{-1}$), closer to the experimental $813$~\cite{Volkenshtein_Co} though still below it.
For FCC Ni, GGA overestimates the magnitude ($-2082~\Omega^{-1}\cdot\mathrm{cm}^{-1}$); QSGW ($-1127~\Omega^{-1}\cdot\mathrm{cm}^{-1}$) is close to the low-temperature measured value ($-1100~\Omega^{-1}\cdot\mathrm{cm}^{-1}$~\cite{Ye_Ni_AHC}), the appropriate comparison for the intrinsic $T=0$ AHC (the room-temperature value is smaller, $-646~\Omega^{-1}\cdot\mathrm{cm}^{-1}$~\cite{Lavine_Ni}).
For the anomalous Nernst response, the measured room-temperature $\alpha_{xy}$ of BCC Fe is small, $\sim0.14$~$\mathrm{A}\cdot\mathrm{m}^{-1}\cdot\mathrm{K}^{-1}$~\cite{Nakayama_FeGa,Chuang}, in line with the modest magnitudes obtained here (Table~\ref{tab:3d}).

The spin moment increases from GGA to QSGW in each metal (per atom, Fe $2.23\to2.24$, Co $1.60\to1.76$, and Ni $0.61\to0.80~\mu_{\mathrm{B}}$, with $\mu_{\mathrm{B}}$ the Bohr magneton), but the change in the AHC does not track it: it reflects the QSGW renormalization of the $d$ bands and the resulting repositioning of the hot spots (Fig.~\ref{fig:FeCoNi}).
For Ni, QSGW shifts the $\sigma_{xy}(E)$ peak in energy while leaving its shape and height almost unchanged, unlike GGA$+U$, which mainly reduces its magnitude~\cite{FuhGuo}.
The QSGW moment of Ni, however, exceeds the experimental $\sim0.6~\mu_{\mathrm{B}}$, reflecting the neglect of transverse spin fluctuations in the \textit{GW} self-energy built within the random-phase approximation~\cite{Sponza_FeNi}.
The QSGW80 (Sec.~\ref{subsec:qsgw}) reduces the moment only slightly ($0.78~\mu_{\mathrm{B}}$) and moves the AHC away from experiment ($-1568~\Omega^{-1}\cdot\mathrm{cm}^{-1}$), whereas a fixed-spin-moment QSGW calculation reproduces the measured moment but gives a poor AHC.
Neither GGA nor QSGW therefore fully describes Ni, and the QSGW agreement in the AHC alone does not establish a correct electronic structure; the residual is attributed to spin fluctuations beyond QSGW~\cite{Sponza_FeNi,Muller_magnon,Paischer_spinflip,Lichtenstein_DMFT}.
\begin{table*}[!t]
	\caption{Spin magnetic moments (in $\mu_{\mathrm{B}}$; total $m_{\mathrm{tot}}$ per formula unit and site-resolved $m_{\mathrm{Fe_I}}$, $m_{\mathrm{Fe_{II}}}$, the latter integrated within the muffin-tin spheres), intrinsic AHC $\sigma_{xy}(E_{\mathrm{F}})$ (in $\Omega^{-1}\cdot\mathrm{cm}^{-1}$), and ANC $\alpha_{xy}$ at $T=300$~K (in $\mathrm{A}\cdot\mathrm{m}^{-1}\cdot\mathrm{K}^{-1}$) for the D0$_3$ ferromagnets Fe$_3X$ ($X=$~Ga, Al, Ge, Si) by GGA and QSGW (and, for Fe$_3$Ga and Fe$_3$Al, QSGW80; $\bm{M}\parallel[001]$), compared with previous calculations and experiment. Dashes: not available. The experimental Fe$_3$Si moment is a $300$~K value, its $\sigma_{xy}$ a $100$~K value~\cite{Wang_Fe3Si}.}
	\label{tab:moments}
	\centering
	\renewcommand{\arraystretch}{1.2}
	\setlength{\tabcolsep}{4pt}
	\begin{tabular}{ll rrr r r}
	\hline\hline
	Compound & Method & $m_{\mathrm{tot}}$ & $m_{\mathrm{Fe_I}}$ & $m_{\mathrm{Fe_{II}}}$ & $\sigma_{xy}$ & $\alpha_{xy}$ \\ \hline
	Fe$_3$Ga & GGA    & $6.24$ & $1.62$ & $1.95$ & $832$ & $2.93$ \\
	         & QSGW   & $6.12$ & $1.45$ & $2.16$ & $620$ & $4.61$ \\
			 & QSGW80 & $6.28$ & $1.50$ & $2.11$ & $647$ & $4.88$ \\
	         & Theory~\cite{Sakai_Fe3X} & $6.69$ & --- & --- & $1148$ & --- \\
			 & Theory~\cite{Stejskal_Fe3Ga} & --- & --- & --- & $967$ & --- \\
	         & Expt.~\cite{Sakai_Fe3X} & $\sim 6.3$ & --- & --- & $\sim 600$ & $\sim 4.8$ \\
	Fe$_3$Al & GGA    & $6.02$ & $1.56$ & $1.95$ &  $268$ & $2.02$ \\
	         & QSGW   & $6.06$ & $1.46$ & $2.12$ &  $364$ & $3.38$ \\
			 & QSGW80 & $6.09$ & $1.47$ & $2.11$ &  $357$ & $3.53$ \\
	         & Theory~\cite{Sakai_Fe3X} & $5.93$ & --- & --- & --- & --- \\
	         & Expt.~\cite{Sakai_Fe3X} & $\sim 6.0$ & --- & --- & $\sim 370$ & $\sim 3.2$ \\
	Fe$_3$Ge & GGA    & $5.68$ & $1.32$ & $2.03$ &  $540$ & $1.91$ \\
	         & QSGW   & $5.27$ & $1.02$ & $2.27$ &  $327$ & $1.13$ \\
	         & Expt.~\cite{Li_Fe3Ge}  & $5.29$ & --- & --- & $\sim 135$ & --- \\
	Fe$_3$Si & GGA    & $5.10$ & $1.08$ & $2.02$ &  $347$ & $0.74$ \\
	         & QSGW   & $5.10$ & $0.97$ & $2.21$ &  $439$ & $1.24$ \\
	         & Expt.~\cite{Wang_Fe3Si}  & $4.6$ & --- & --- & $\sim 110$ & $\sim 2.8$ \\
	\hline\hline
	\end{tabular}
\end{table*}
More generally, temperature enters our calculations only through the Fermi--Dirac distribution in Eqs.~(\ref{eq:ahc_def})--(\ref{eq:anc_conv}), applied to the $T=0$ band structure; the effects of magnons and phonons, which modify the measured responses at finite temperature, are not included~\cite{Miyasato_expt,Kodderitzsch_corr}, and accounting for them is left for future work.

\subsection{Electronic structure and transverse response of Fe$_3$\textit{X} (\textit{X}=Ga, Al, Ge, Si)}\label{subsec:fe3z}

Before addressing the transverse transport of the D0$_3$ family, we examine how QSGW reshapes the electronic structure and magnetism of the iron-based ferromagnets Fe$_3X$ ($X=$~Ga, Al, Ge, Si), which underlie their Berry-curvature response.
In the D0$_3$ structure, the iron atoms occupy two inequivalent sublattices: the tetrahedrally coordinated Fe$_{\mathrm{I}}$ (8c) and the octahedrally coordinated Fe$_{\mathrm{II}}$ (4b), whose distinct local environments carry different spin moments.
The states near $E_{\mathrm{F}}$ are dominated by the Fe $d$ orbitals of these two sublattices, whose spin-resolved density of states and crystal-field ($t_{2g}$/$e_g$) character are shown in Fig.~S7, and the corresponding site-resolved orbital-projected band structures of Fe$_3$Ga and Fe$_3$Al in Figs.~S8 and S9~\cite{suppl}.
In all four compounds, the majority-spin $d$ bands are largely filled while the minority-spin $d$ bands cross $E_{\mathrm{F}}$, and the bands that form the spin--orbit-gapped nodal web near $E_{\mathrm{F}}$ are predominantly of Fe$_\mathrm{I}$-$d$ character.
Relative to GGA, the QSGW self-energy narrows the occupied $d$ bands and shifts them to slightly deeper binding energies, sharpening the $d$-derived structures and repositioning the near-$E_{\mathrm{F}}$ nodal-web features that control the transverse response (Sec.~\ref{subsec:fe3z_anc}).

The calculated spin magnetic moments are listed in Table~\ref{tab:moments}.
At the GGA level, the total moment per formula unit decreases along the series as the number of valence electrons per formula unit, $N_v$, increases, from $6.24$ ($6.02$)~$\mu_{\mathrm{B}}$ for Fe$_3$Ga (Fe$_3$Al) with $N_v=27$ to $5.68$ ($5.10$)~$\mu_{\mathrm{B}}$ for Fe$_3$Ge (Fe$_3$Si) with $N_v=28$. These values are in reasonable agreement with the measured moments and with previous first-principles calculations for Fe$_3$Ga~\cite{Paduani_Fe3Ga} and Fe$_3$Al~\cite{Lechermann_Fe3Al}.
The moment is carried almost entirely by the Fe atoms, with the octahedral Fe$_{\mathrm{II}}$ (4b) carrying a larger moment ($1.95$--$2.27~\mu_{\mathrm{B}}$) than the more strongly hybridized tetrahedral Fe$_{\mathrm{I}}$ (8c) ($0.97$--$1.62~\mu_{\mathrm{B}}$).
QSGW redistributes the moment between the sublattices: relative to GGA, it systematically reduces the Fe$_{\mathrm{I}}$ moment and enhances the Fe$_{\mathrm{II}}$ moment (for Fe$_3$Ga, $m_{\mathrm{Fe_I}}$: $1.62\!\to\!1.45~\mu_{\mathrm{B}}$ and $m_{\mathrm{Fe_{II}}}$: $1.95\!\to\!2.16~\mu_{\mathrm{B}}$, similarly for the other members), while the total moment changes only modestly and stays close to experiment.

Turning to the transverse transport, we evaluate $\sigma_{xy}(E)$ for all four Fe$_3X$ compounds on both GGA and QSGW MLO Hamiltonians and obtain the ANC $\alpha_{xy}(T)$ from Eq.~(\ref{eq:anc_conv}).
At the GGA level, our results are consistent with previous calculations: the GGA $\sigma_{xy}(E)$ of Fe$_3$Ga agrees in energy dependence and overall shape with the all-electron FLAPW result of Ref.~\cite{Stejskal_Fe3Ga} and the OpenMX result of Ref.~\cite{Sakai_Fe3X} (Fig.~S5~\cite{suppl}), and its ANC at $300$~K, $\alpha_{xy}=2.9~\mathrm{A}\cdot\mathrm{m}^{-1}\cdot\mathrm{K}^{-1}$, is comparable to the maximum ANC of the earlier GGA calculations ($1.7$--$3.3~\mathrm{A}\cdot\mathrm{m}^{-1}\cdot\mathrm{K}^{-1}$~\cite{Stejskal_Fe3Ga,Sakai_Fe3X}), confirming the fidelity of the MLO-interpolated transport.
\begin{figure*}[tbp]
	\centering
	\includegraphics[width=0.95\textwidth]{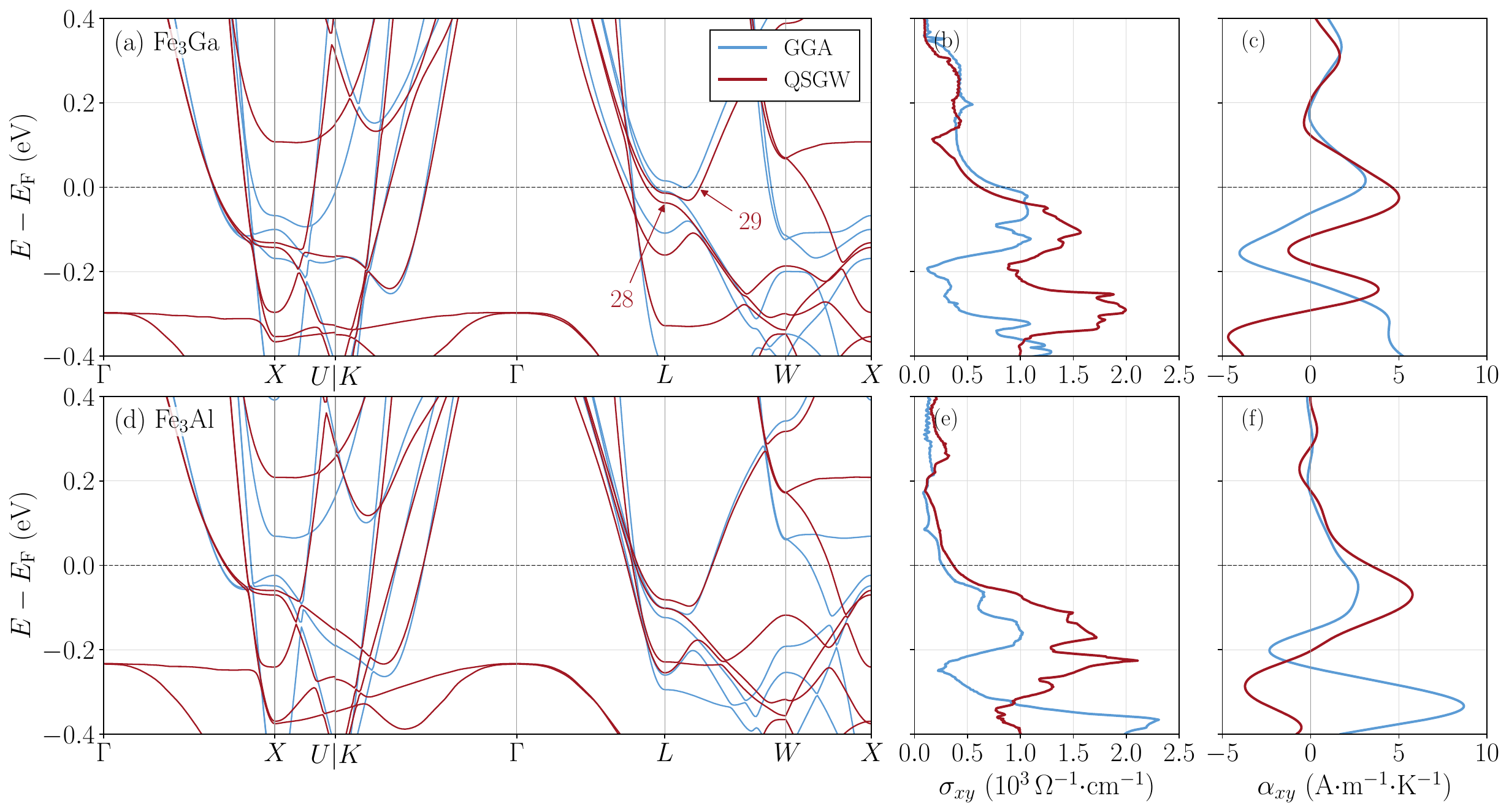}
	\caption{Electronic-correlation effect on the anomalous Hall and Nernst responses of the D0$_3$ ferromagnets (a)--(c)~Fe$_3$Ga and (d)--(f)~Fe$_3$Al by GGA (blue) and QSGW (red). For each compound, from left to right: band structure near $E_{\mathrm{F}}$ along the high-symmetry $k$-path [(a),(d)]; the energy-resolved AHC $\sigma_{xy}(E)$ (in $10^3~\Omega^{-1}\cdot\mathrm{cm}^{-1}$) [(b),(e)]; and the energy-resolved ANC $\alpha_{xy}(E)$ (in $\mathrm{A}\cdot\mathrm{m}^{-1}\cdot\mathrm{K}^{-1}$) [(c),(f)], obtained from $\sigma_{xy}(E)$ via Eq.~(\ref{eq:anc_conv}). The horizontal dashed line marks $E_{\mathrm{F}}$. In (a), the QSGW bands 28 and 29, whose Fermi-surface sheets near $L$ are analyzed in Fig.~\ref{fig:Fe3Ga_fsberry}, are labeled.}
	\label{fig:Fe3Ga_anc}
\end{figure*}

\begin{figure*}[tbp]
	\centering
	\includegraphics[width=\textwidth,height=0.52\textheight,keepaspectratio]{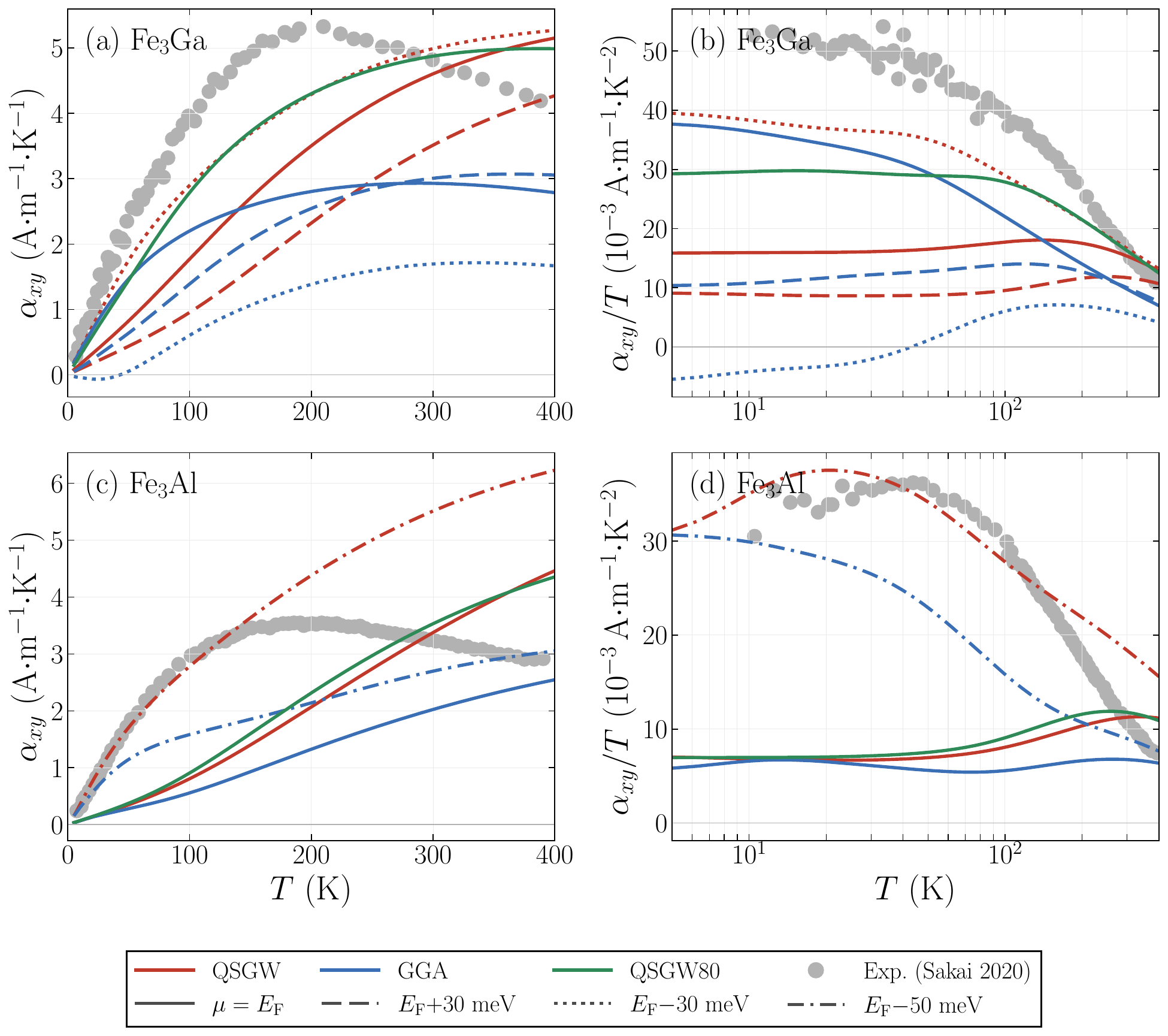}
	\caption{Anomalous Nernst conductivity of the D0$_3$ ferromagnets Fe$_3$Ga [(a),(b)] and Fe$_3$Al [(c),(d)] by QSGW (red) and GGA (blue), with the QSGW80 (green) for Fe$_3$Ga and Fe$_3$Al, compared with the single-crystal measurements of Ref.~\cite{Sakai_Fe3X} (gray circles). (a),(c)~Temperature dependence $\alpha_{xy}(T)$, evaluated from $\sigma_{xy}(E)$ via Eq.~(\ref{eq:anc_conv}). (b),(d)~The same data plotted as $\alpha_{xy}/T$ versus $T$ on a logarithmic temperature axis (the Mott representation). Line styles denote a rigid Fermi-level offset: $\mu=E_{\mathrm{F}}$ (solid), $E_{\mathrm{F}}+30$~meV (dashed), and $E_{\mathrm{F}}-30$~meV (dotted) for Fe$_3$Ga, and $\mu=E_{\mathrm{F}}$ (solid) and $E_{\mathrm{F}}-50$~meV (dash-dotted) for Fe$_3$Al.}
	\label{fig:Fe3Ga_alphaT}
\end{figure*}

Figure~\ref{fig:Fe3Ga_anc} illustrates the effect of QSGW for the two giant-ANE members of the family, Fe$_3$Ga [(a)--(c)] and Fe$_3$Al [(d)--(f)], both in the ground-state D0$_3$ structure, showing for each the band structure near $E_{\mathrm{F}}$ together with the energy-resolved AHC $\sigma_{xy}(E)$ and ANC $\alpha_{xy}(E)$ by GGA and QSGW.
In both compounds, the nodal-web-derived features place a steep $\sigma_{xy}(E)$ near $E_{\mathrm{F}}$, so that $\alpha_{xy}(E)$ is large and oscillatory around $E_{\mathrm{F}}$.
Along the high-symmetry path (Fig.~S10~\cite{suppl}), the corresponding Berry curvature consists of sharp peaks mainly near the $L$ point.
QSGW shifts these peaks and changes their weights, and at $E=E_{\mathrm{F}}-0.1$~eV, where the QSGW $\sigma_{xy}(E)$ of Fe$_3$Ga has its maximum closest to $E_{\mathrm{F}}$, it produces a strong peak just beyond $L$.
These results are robust against the magnetization direction: for $\bm{M}\parallel[110]$ and $[111]$, $\sigma_{xy}(E_{\mathrm{F}})$ differs only modestly from that for $\bm{M}\parallel[001]$ compared with the GGA$\to$QSGW change (Fig.~S11~\cite{suppl}).
The two $N_v=27$ members Fe$_3$Ga and Fe$_3$Al carry the largest responses, their nodal web sitting closest to $E_{\mathrm{F}}$; in the $N_v=28$ compounds Fe$_3$Ge and Fe$_3$Si, the additional electron raises $E_{\mathrm{F}}$ above the steepest part of $\sigma_{xy}(E)$ (Fig.~S12~\cite{suppl}), reducing the AHC.
The main effect is the QSGW correction to the giant ANE (Table~\ref{tab:moments}).
For Fe$_3$Ga, the GGA $\alpha_{xy}$ stays around $3~\mathrm{A}\cdot\mathrm{m}^{-1}\cdot\mathrm{K}^{-1}$ near room temperature, well below the measured giant ANC of $\approx5~\mathrm{A}\cdot\mathrm{m}^{-1}\cdot\mathrm{K}^{-1}$~\cite{Sakai_Fe3X} [Fig.~\ref{fig:Fe3Ga_alphaT}(a)], whereas QSGW increases $\alpha_{xy}$ to nearly $5~\mathrm{A}\cdot\mathrm{m}^{-1}\cdot\mathrm{K}^{-1}$, corresponding to experiment; because the calculated and measured temperature dependences differ (Sec.~\ref{subsec:fe3z_anc}), this agreement in magnitude should be read together with the full $\alpha_{xy}(T)$ curves.
For Fe$_3$Al, QSGW likewise improves the agreement, raising $\alpha_{xy}(300~\mathrm{K})$ from $2.0$ (GGA) to $3.4~\mathrm{A}\cdot\mathrm{m}^{-1}\cdot\mathrm{K}^{-1}$, close to the measured $\sim3.2~\mathrm{A}\cdot\mathrm{m}^{-1}\cdot\mathrm{K}^{-1}$~\cite{Sakai_Fe3X}; the temperature dependence, however, is not reproduced by either method [Fig.~\ref{fig:Fe3Ga_alphaT}(c)], which reflects the sensitivity of the nodal-web response to the precise band positions near $E_{\mathrm{F}}$. Finite-temperature magnon effects, antisite or B2 disorder, and off-stoichiometry may also contribute.
The effect of the QSGW80 on the temperature dependence is discussed in Sec.~\ref{subsec:fe3z_anc}.
For Fe$_3$Si, both GGA ($0.7~\mathrm{A}\cdot\mathrm{m}^{-1}\cdot\mathrm{K}^{-1}$) and QSGW ($1.2~\mathrm{A}\cdot\mathrm{m}^{-1}\cdot\mathrm{K}^{-1}$) remain well below the measured maximum of $\sim3.0~\mathrm{A}\cdot\mathrm{m}^{-1}\cdot\mathrm{K}^{-1}$ at $\sim340$~K~\cite{Wang_Fe3Si}.
The AHC responds in a compound-specific way: QSGW lowers $\sigma_{xy}(E_{\mathrm{F}})$ for Fe$_3$Ga ($832\!\to\!620~\Omega^{-1}\cdot\mathrm{cm}^{-1}$, close to the measured $\sim600~\Omega^{-1}\cdot\mathrm{cm}^{-1}$~\cite{Sakai_Fe3X}) and Fe$_3$Ge ($540\!\to\!327~\Omega^{-1}\cdot\mathrm{cm}^{-1}$) but raises it for Fe$_3$Al ($268\!\to\!364~\Omega^{-1}\cdot\mathrm{cm}^{-1}$) and Fe$_3$Si ($347\!\to\!439~\Omega^{-1}\cdot\mathrm{cm}^{-1}$). This is because the QSGW-induced repositioning of the nodal web moves $E_{\mathrm{F}}$ onto a rising or falling flank of the steep $\sigma_{xy}(E)$, depending on the compound.
Notably, for Fe$_3$Ga, QSGW moves the AHC (toward the measured $\sim600~\Omega^{-1}\cdot\mathrm{cm}^{-1}$) and the ANC (toward the measured $\approx5~\mathrm{A}\cdot\mathrm{m}^{-1}\cdot\mathrm{K}^{-1}$) into agreement with experiment simultaneously.
This concurrent correction of value and slope is independent evidence that QSGW places the nodal web at the correct energy relative to $E_{\mathrm{F}}$, not a coincidence reproducible by a single rigid shift of $\mu$.
An on-site non-local correction by a Hubbard $U$ ($U=1$ and $2$~eV) to the Fe-$3d$ states within GGA$+U$ further enhances $\sigma_{xy}(E_{\mathrm{F}})$ of Fe$_3$Ga and reduces $|\alpha_{xy}|$ at room temperature, moving both away from experiment (Fig.~S13~\cite{suppl}).
The simultaneous improvement of the AHC and ANC thus requires the self-energy of $GW$ rather than an on-site Coulomb correction.

\begin{figure*}[tbp]
	\centering
	\includegraphics[width=0.92\textwidth]{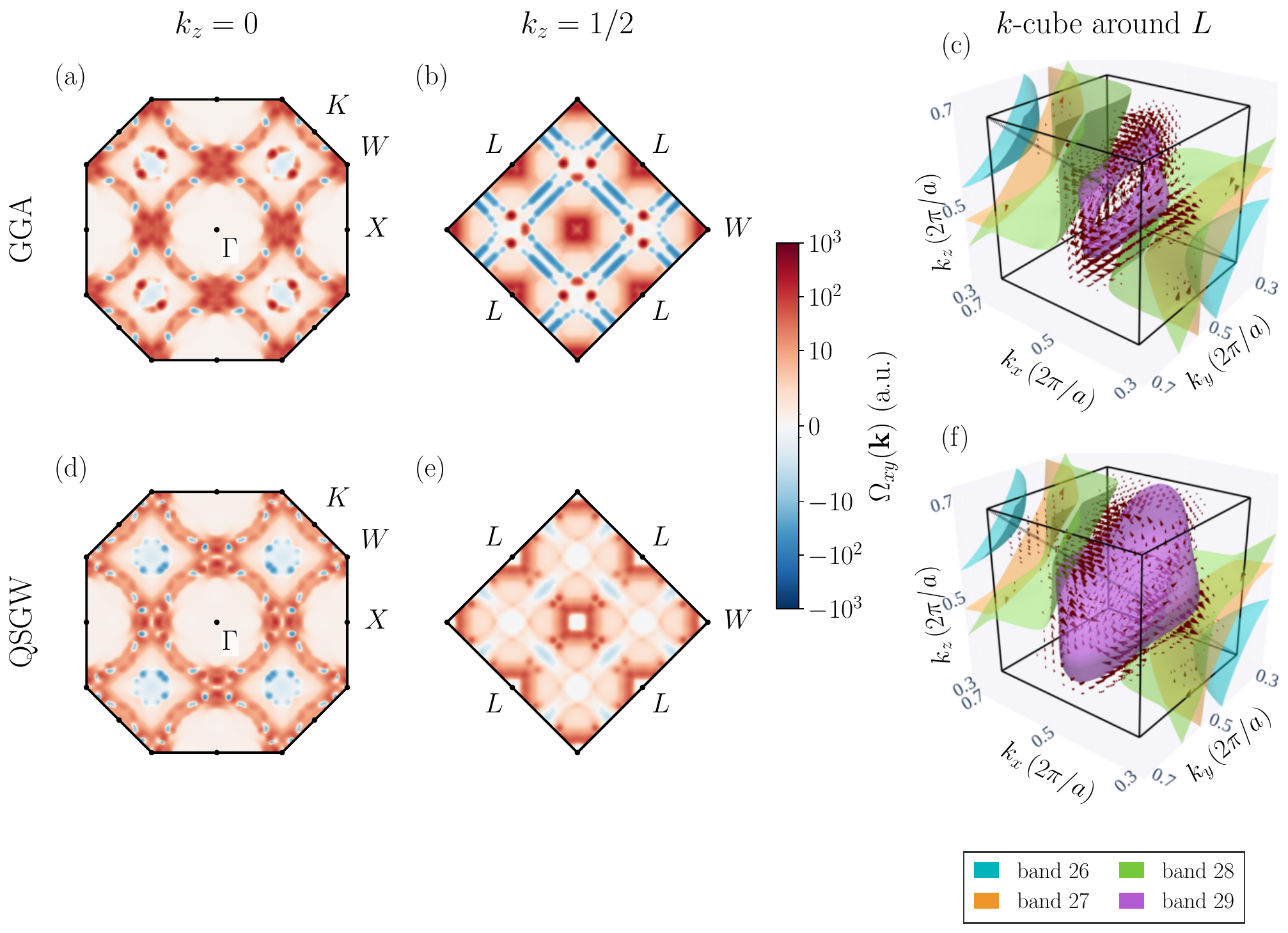}
	\caption{Berry curvature and Fermi surface of D0$_3$ Fe$_3$Ga at the GGA [(a)--(c)] and QSGW [(d)--(f)] levels. (a),(d)~Momentum-resolved Berry curvature $\Omega_{xy}(\kk)$ in the $k_z=0$ plane and (b),(e)~in the $k_z=1/2$ plane of the Brillouin zone (color bar in arbitrary units, red/blue for positive/negative; high-symmetry points indicated). (c),(f)~Fermi-surface sheets of bands 26 (cyan), 27 (orange), 28 (green), and 29 (purple) in a cube of $k$ space centered on the $L$ point (axes $k_x$, $k_y$, $k_z$ in units of $2\pi/a$), with the momentum-space Berry curvature shown as dark red cones (length $\propto|\bm{\Omega}|$).}
	\label{fig:Fe3Ga_fsberry}
\end{figure*}

\subsection{Anomalous Nernst effect of Fe$_3$Ga and Fe$_3$Al and its microscopic origin}\label{subsec:fe3z_anc}

Figure~\ref{fig:Fe3Ga_alphaT} is the central result of this work: a direct, quantitative comparison of the calculated and measured ANC for Fe$_3$Ga and Fe$_3$Al.
Panels (a) and (c) show the temperature dependence $\alpha_{xy}(T)$ of D0$_3$ Fe$_3$Ga and Fe$_3$Al by GGA (blue) and QSGW (red), together with the QSGW80 (green) and the single-crystal measurements of Ref.~\cite{Sakai_Fe3X} (circle markers); the different line styles correspond to rigid Fermi-level shifts of a few tens of meV (see legend), an approximation for the composition (valence-electron) tuning across the series.
In Figs.~\ref{fig:Fe3Ga_alphaT}(a) and \ref{fig:Fe3Ga_alphaT}(c), the QSGW $\alpha_{xy}(T)$ of Fe$_3$Ga and Fe$_3$Al reaches the measured magnitude near room temperature, which GGA underestimates.

At $\mu=E_{\mathrm{F}}$, the temperature dependence of Fe$_3$Ga is reproduced less well than its magnitude.
The measured $\alpha_{xy}$ rises to a maximum $|\alpha_{xy}|\approx5$~$\mathrm{A}\cdot\mathrm{m}^{-1}\cdot\mathrm{K}^{-1}$ near $T\approx225$~K and then decreases, whereas the QSGW $\alpha_{xy}(T)$ still rises across the plotted range ($T\lesssim400$~K); the close agreement near room temperature is therefore partly a curve crossing.
The QSGW80 (green) captures much of this turnover: its $\alpha_{xy}(T)$ levels off at $\approx5$~$\mathrm{A}\cdot\mathrm{m}^{-1}\cdot\mathrm{K}^{-1}$ above $T\approx350$~K while preserving the magnitude, consistent with the tendency of pure QSGW to overestimate the exchange splitting slightly.
The remaining differences are expected, since the intrinsic, rigid-band $T=0$ calculation omits the finite-temperature band and magnetization renormalization and the magnon and spin-fluctuation contributions to the measured $\alpha_{xy}(T)$.

Figures~\ref{fig:Fe3Ga_alphaT}(b) and \ref{fig:Fe3Ga_alphaT}(d) show the same data as $\alpha_{xy}/T$ versus temperature on a logarithmic axis---the natural form of the Mott relation, since at low temperature $\alpha_{xy}/T\to-(\pi^2 k_{\mathrm{B}}^2/3e)\,(d\sigma_{xy}/dE)|_{\mu}$ is a constant fixed by the slope of $\sigma_{xy}(E)$ at the chemical potential.
Each curve accordingly saturates at low $T$, with a height set by that slope, and decreases at higher $T$ as the thermal window samples a wider part of $\sigma_{xy}(E)$; the measured $\alpha_{xy}/T$ (circle markers) shows the same plateau and decrease.
For Fe$_3$Ga [Fig.~\ref{fig:Fe3Ga_alphaT}(b)], the QSGW80 and the QSGW curve with $\mu=E_{\mathrm{F}}-30$~meV follow the measured decrease above $\sim100$~K and nearly coincide with the data above $\sim200$~K, while their low-temperature plateaus reach about $55$--$75\%$ of the measured value; the GGA curve, in contrast, starts to decrease already at $\sim20$~K and lies below the data at all temperatures.
The QSGW description of Fe$_3$Ga is thus broadly consistent with experiment in both magnitude and temperature dependence.
For Fe$_3$Al [Fig.~\ref{fig:Fe3Ga_alphaT}(d)], all curves at $\mu=E_{\mathrm{F}}$ give a plateau about five times smaller than measured; with $\mu=E_{\mathrm{F}}-50$~meV, QSGW reproduces the measured plateau and its decrease up to $\sim200$~K but decreases more slowly than the data at higher temperatures, whereas the shifted GGA curve remains below the plateau.
These rigid shifts of a few tens of meV act as a proxy for the composition and off-stoichiometry that set the Fermi level of the samples relative to the nodal web.

To trace the microscopic origin of the QSGW correction, we examine the Berry curvature over the BZ and the Fermi-surface features that carry it (Fig.~\ref{fig:Fe3Ga_fsberry}).
Figure~\ref{fig:Fe3Ga_fsberry}(a),(d) and (b),(e) show the momentum-resolved Berry curvature $\Omega_{xy}(\kk)$ in the $k_z=0$ and $k_z=1/2$ planes of the BZ at the GGA and QSGW levels.
In both functionals, the curvature is concentrated on narrow lines that trace the spin--orbit-gapped nodal web.
QSGW largely preserves the main structure of this web but shifts the energies of the gapped crossings relative to $E_{\mathrm{F}}$, and hence the intensity of each line.
The effect is most evident in the $k_z=1/2$ plane [Fig.~\ref{fig:Fe3Ga_fsberry}(b),(e)]: the strong, sign-alternating lines running along the zone diagonals toward the $L$ points in GGA are markedly weakened under QSGW as their spin--orbit gaps move off $E_{\mathrm{F}}$, whereas in the $k_z=0$ plane [Fig.~\ref{fig:Fe3Ga_fsberry}(a),(d)] the pattern around $\Gamma$ and along $\Gamma$--$X$ is preserved with only a modest reduction in intensity.
The same energy shift reconstructs the Fermi surface near $L$ [Fig.~\ref{fig:Fe3Ga_fsberry}(c),(f)]: the band-29 sheet (purple) changes from a ring structure in GGA to a filled pocket in QSGW, and the Berry curvature (dark red cones) concentrates in the small spin--orbit gap between the band-28 (green) and band-29 sheets [see also the labeled bands in Fig.~\ref{fig:Fe3Ga_anc}(a)], similar to the behavior discussed in Ref.~\cite{Stejskal_flux}.
Because QSGW mainly shifts the energies of the spin--orbit gaps rather than the main structure of the nodal web, it reshapes $\sigma_{xy}(E)$ near $E_{\mathrm{F}}$ almost rigidly and steepens its local slope there.
Elsewhere in the zone, the QSGW effect reduces the Berry curvature: the contributions around the $W$ point and at $k_x=k_y=0$, $k_z=1/2$ likewise diminish under QSGW (Fig.~S14~\cite{suppl}), so that the band-28/29 gap region near $L$ dominates the QSGW steepening of $\sigma_{xy}(E)$.
This steepened slope of $\sigma_{xy}(E)$ near $E_{\mathrm{F}}$ (Fig.~\ref{fig:Fe3Ga_anc}) is the momentum-space origin of the QSGW enhancement of the Fe$_3$Ga ANC from $\approx3$ to nearly $5~\mathrm{A}\cdot\mathrm{m}^{-1}\cdot\mathrm{K}^{-1}$ (Fig.~\ref{fig:Fe3Ga_alphaT}); the same slices-and-$L$-cube analysis evaluated at the maximum of $\sigma_{xy}(E)$ closest to $E_{\mathrm{F}}$, $E=E_{\mathrm{F}}-0.1$~eV, is shown in Fig.~S15~\cite{suppl}.

\section{SUMMARY}\label{sec:summary}
We have quantified the effect of electronic correlations on the intrinsic AHC and ANC of itinerant ferromagnets by evaluating them on QSGW electronic structures and comparing systematically with GGA results. 
The Berry-curvature integral is performed in the non-orthogonal MLO basis of ecalj, which interpolates a QSGW Hamiltonian directly and returns the full energy-resolved $\sigma_{xy}(E)$ and $\alpha_{xy}(T)$.

For BCC Fe and HCP Co, the QSGW renormalization of the $d$ bands relocates the Berry-curvature hot spots and raises the AHC toward experiment. For FCC Ni, QSGW brings the AHC ($-1127~\Omega^{-1}\cdot\mathrm{cm}^{-1}$) close to the low-temperature measured value ($-1100~\Omega^{-1}\cdot\mathrm{cm}^{-1}$) but overestimates the Ni moment, so that neither GGA nor QSGW fully describes Ni, the residual pointing to corrections beyond QSGW, such as ladder diagrams.

For the D0$_3$ ferromagnets Fe$_3X$ ($X=$~Ga, Al, Ge, Si), QSGW increases the ANC of Fe$_3$Ga to nearly $5~\mathrm{A}\cdot\mathrm{m}^{-1}\cdot\mathrm{K}^{-1}$, corresponding to the measured giant ANC that GGA underestimates, and likewise improves that of Fe$_3$Al, while the AHC changes compound-specifically as the nodal web is repositioned relative to $E_{\mathrm{F}}$. Momentum-resolved Berry-curvature analysis traces the Fe$_3$Ga enhancement to a QSGW reshaping of the Fermi surface near $L$, with the curvature concentrated in the spin--orbit gap between the band-28 and band-29 sheets, and the QSGW80 further improves the temperature dependence of the Fe$_3$Ga ANC.

More broadly, these results show that the QSGW$+$MLO approach constitutes a reliable first-principles method for Berry-curvature transport.
Both of its ingredients are free of material-specific adjustable parameters: QSGW determines the quasiparticle band structure self-consistently without a Hubbard $U$, and the MLO basis is obtained by a single-pass projection whose only material-specific input is the list of valence orbitals on each site.
The entire workflow, from the self-consistent electronic structure to $\sigma_{xy}(E)$ and $\alpha_{xy}(T)$, can therefore be run automatically and applied uniformly across materials, making it suitable for high-throughput screening of anomalous Hall and Nernst materials.
The same framework extends directly to the spin and orbital Hall conductivities.

\section*{ACKNOWLEDGMENTS}
This work was partly supported by JSPS KAKENHI (Grant Nos.~22K04909, 23H05449, 23H05457, 25KJ1749), by JST, the establishment of university fellowships towards the creation of science technology innovation (Grant No.~JPMJFS2125), and by the NIMS Internship Program (National Institute for Materials Science, Japan).
During the completion of this work, we frequently used VESTA~\cite{VESTA} and fermisurfer~\cite{Fermisurfer} to visualize the crystal structures and the Fermi surfaces, and SeeK-path~\cite{Seekpath} to determine the high-symmetry $k$-point paths.
We also used Claude Code (Anthropic) to assist with drafting and editing the manuscript and with analysis and plotting scripts; the authors reviewed and verified all content and take full responsibility for the work.

\appendix
\section{Construction of the MLO localized Hamiltonian}\label{app:mlo}
Here we explain how to obtain the MTO-based localized orbitals (MLOs) used as the basis of the real-space model Hamiltonian $H^{\RR}_{ij}$ and overlap matrix $S^{\RR}_{ij}$ of Sec.~\ref{subsec:mlo}.
The model is built to reproduce the original result of the PMT method~\cite{PMT}, which uses MTOs~$\oplus$~APWs as its basis; the Hamiltonian in the MLO basis is thus a low-energy model of the PMT Hamiltonian.
The MLOs play the role of maximally localized Wannier functions~\cite{Marzari_FD,Souza_disentangle,Marzari_RMP}, but are obtained by a single projection without iterative localization.
We illustrate how the construction works for a semiconductor (Si) and a ferromagnetic metal (BCC Fe).

\subsection{MTO subspace}
The PMT method~\cite{PMT} uses the mixed basis of MTOs and APWs.
An MTO $\chi_a(\bm{r}-\bm{\tau}_b-\RR)$, $a\equiv(b,\ell,m,\kappa)$, is a smooth Hankel function~\cite{PMT} of angular momentum $\ell m$ centered at the atom $b$ located at $\bm{\tau}_b$ in the unit cell $\RR$, specified by a smoothing radius and a decay energy labeled by $\kappa$ (both depending on the atomic species of $b$), whose tails are augmented within every muffin-tin sphere by the radial solutions $\phi_\ell(r)$ of the Schr\"odinger equation and their energy derivatives $\dot\phi_\ell(r)$; the APWs are augmented in the same manner.
The Bloch sums $\chi_{a\kk}(\bm{r})=\sum_{\RR}e^{i2\pi\kk\cdot\RR}\chi_a(\bm{r}-\bm{\tau}_b-\RR)$ of the MTOs together with the APWs form the PMT basis $\{|\chi_{\alpha\kk}\rangle\}_{\alpha=1}^{N_{\mathrm{PMT}}}$, with overlap $(S^{\mathrm{PMT}}_{\kk})_{\alpha\beta}=\langle\chi_{\alpha\kk}|\chi_{\beta\kk}\rangle$ and Hamiltonian $(H^{\mathrm{PMT}}_{\kk})_{\alpha\beta}=\langle\chi_{\alpha\kk}|\hat{H}|\chi_{\beta\kk}\rangle$.
In the usual setup, we use $\sim50$ MTOs per atom, i.e.\ a few $\kappa$ channels for each $\ell m$ together with local orbitals for semicore states.
Among them, we select the target MTO subspace $\{|\chi^{\mathrm{MTO}}_{i\kk}\rangle\}_{i=1}^{N_{\mathrm{MLO}}}$, the first $\kappa$ channel of the chemically relevant $\ell m$ at each site, whose members correspond one-to-one to the MLOs.
For the systems of this work, we use $sp^3d^5$ on every site, so that the number of MTOs per site, which equals the number of MLOs per site, is nine.
The remaining PMT basis functions (the APWs and the other MTO channels) are discarded to reach the compact MLO subspace.
The choice of the MTO subspace is the only material-specific input, but it is virtually automatic: one simply lists the valence $\ell m$ channels of each atom, which defines the model, and no adjustable parameter is involved.

\subsection{Projection through the MTO eigenstates}
For each $\kk$ (and spin), two auxiliary generalized eigenproblems are solved: the full PMT problem, $H^{\mathrm{PMT}}_{\kk}C=\varepsilon S^{\mathrm{PMT}}_{\kk}C$, yielding $\{|\psi^{\mathrm{PMT}}_{i\kk}\rangle,\varepsilon^{\mathrm{PMT}}_{i\kk}\}$, and the same problem restricted to the MTO sub-block of $H^{\mathrm{PMT}}_{\kk}$ and $S^{\mathrm{PMT}}_{\kk}$, yielding $\{|\psi^{\mathrm{MTO}}_{j\kk}\rangle,\varepsilon^{\mathrm{MTO}}_{j\kk}\}$ with expansion coefficients $C^{\mathrm{MTO}}_{\kk}$ in the MTO basis.
Both sets are orthonormal, and since the MTO eigenstates lie inside the PMT Hilbert space the cross-overlaps
\begin{align}
	f_{ij,\kk}\equiv\langle\psi^{\mathrm{PMT}}_{i\kk}|\psi^{\mathrm{MTO}}_{j\kk}\rangle, \qquad \sum_i|f_{ij,\kk}|^2=1, \label{eq:mlo_f}
\end{align}
are the coefficients of the resolution of the identity of the PMT space restricted to the MTO subspace.
The MLO functions are defined by inserting this resolution, weighted by a matrix $\theta_{ij,\kk}$, between the PMT eigenstates and the MTO trial orbitals,
\begin{align}
	|F^{\mathrm{MLO}}_{m\kk}\rangle &= \sum_{ij}|\psi^{\mathrm{PMT}}_{i\kk}\rangle\, A_{ij,\kk}\,\langle\psi^{\mathrm{MTO}}_{j\kk}|\chi^{\mathrm{MTO}}_{m\kk}\rangle, \nonumber\\
	A_{ij,\kk} &= f_{ij,\kk}\,\theta_{ij,\kk}. \label{eq:mlo_def}
\end{align}
For $\theta_{ij,\kk}\equiv1$, the operator $\sum_{ij}|\psi^{\mathrm{PMT}}_{i\kk}\rangle f_{ij,\kk}\langle\psi^{\mathrm{MTO}}_{j\kk}|$ is the projector onto the MTO subspace and Eq.~(\ref{eq:mlo_def}) returns the bare MTO basis, $|F^{\mathrm{MLO}}_{m\kk}\rangle=|\chi^{\mathrm{MTO}}_{m\kk}\rangle$, whose Hamiltonian (the MTO sub-block alone) reproduces the PMT bands only crudely (for BCC Fe the rms band error over $E_{\mathrm{F}}-12$ to $E_{\mathrm{F}}+5$~eV is $0.3$~eV).
The weight $\theta$ instead reconstructs each MLO from the low-energy PMT eigenstates only, so that the model spans those eigenstates exactly while retaining the shape and symmetry of the MTOs; the entire content of the construction is therefore the choice of $\theta$.

\subsection{Weight function}
We use a simple form of $\theta_{ij,\kk}$ given as
\begin{align}
	\theta_{ij,\kk} &= f\!\left(\frac{\varepsilon^{\mathrm{PMT}}_{i\kk}-\varepsilon^{\mathrm{cut}}_{j\kk}}{w}\right), \quad f(x)=\frac{1}{e^{x}+1}, \nonumber\\
	\varepsilon^{\mathrm{cut}}_{j\kk} &= \max\!\left(\varepsilon_{\mathrm{CBM}}+\Delta,\;\varepsilon^{\mathrm{MTO}}_{j\kk}\right). \label{eq:mlo_fermi}
\end{align}
Here $\varepsilon_{\mathrm{CBM}}$ is the global conduction-band minimum obtained from the Brillouin-zone integration of the self-consistent calculation; for a metal it is the lowest level above $E_{\mathrm{F}}$, i.e.\ $\varepsilon_{\mathrm{CBM}}\simeq E_{\mathrm{F}}$, so a single definition covers metals and insulators.
The two arguments of the maximum play different roles.
The self-referential term $\varepsilon^{\mathrm{MTO}}_{j\kk}$ guarantees $\mathrm{rank}(A_{\kk})=N_{\mathrm{MLO}}$ and preserves the bandwidth of each orbital; by itself it suffices for isolated localized bands (e.g.\ $4f$ manifolds).
The floor $\varepsilon_{\mathrm{CBM}}+\Delta$ is independent of $j$ and gives unit weight to every PMT state up to $\Delta$ above the band edge, which is the requirement that the model be accurate in the whole energy region containing $E_{\mathrm{F}}$.
Thus, $\Delta$ declares how far above the band edge the model is required to be accurate and is not a fitting parameter, while the width $w$ of the fall-off above the floor is the only adjustable quantity.
The truncation is smooth rather than sharp so that $A_{ij,\kk}$ is smooth in $\kk$ and $H^{\RR}_{ij}$ decays rapidly with $|\RR|$.
In the limit $w\to\infty$, $\theta\to1/2$ and $A\propto f$, so the MLO reverts to the bare MTO basis; the band error increases monotonically beyond the optimal $w$ toward that limit, so no additional constraint is needed to keep the model away from it.
The defaults are $\Delta=w=2.0$~eV, common to all materials, so that no material-specific adjustment is needed beyond the choice of the MTO subspace (the settings used for the calculations of this work are given in Sec.~\ref{subsec:comp}).
(The optimal $w$ is about $2$~eV for semiconductors and about $11$~eV for the elemental transition metals Fe and Cu, but a common $w$ of a few eV is adequate for the transport window near $E_{\mathrm{F}}$.)

\begin{figure*}[tp]
	\centering
	\includegraphics[width=0.85\textwidth]{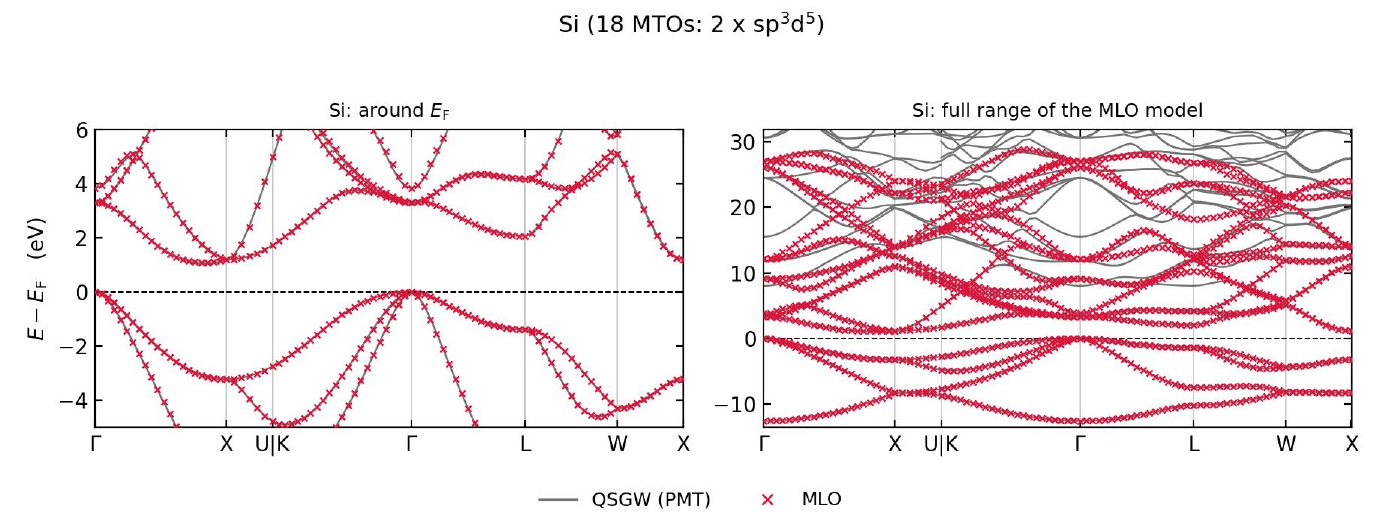}
	\caption{MLO-interpolated bands of Si (red crosses; $18$ MTOs, $sp^3d^5$ on each atom, $\Delta=w=2.0$~eV, $6^3$ construction mesh) superimposed on the QSGW PMT bands (gray lines). Left: region around $E_{\mathrm{F}}$ (set to the valence-band maximum). Right: the full energy range over which the MLO model extends. The model coincides with the reference from the bottom of the valence band to about $+5$~eV and then departs smoothly, without ringing, up to $\sim29$~eV.}
	\label{fig:Si_MLO_app}
\end{figure*}

\begin{figure*}[tp]
	\centering
	\includegraphics[width=0.85\textwidth]{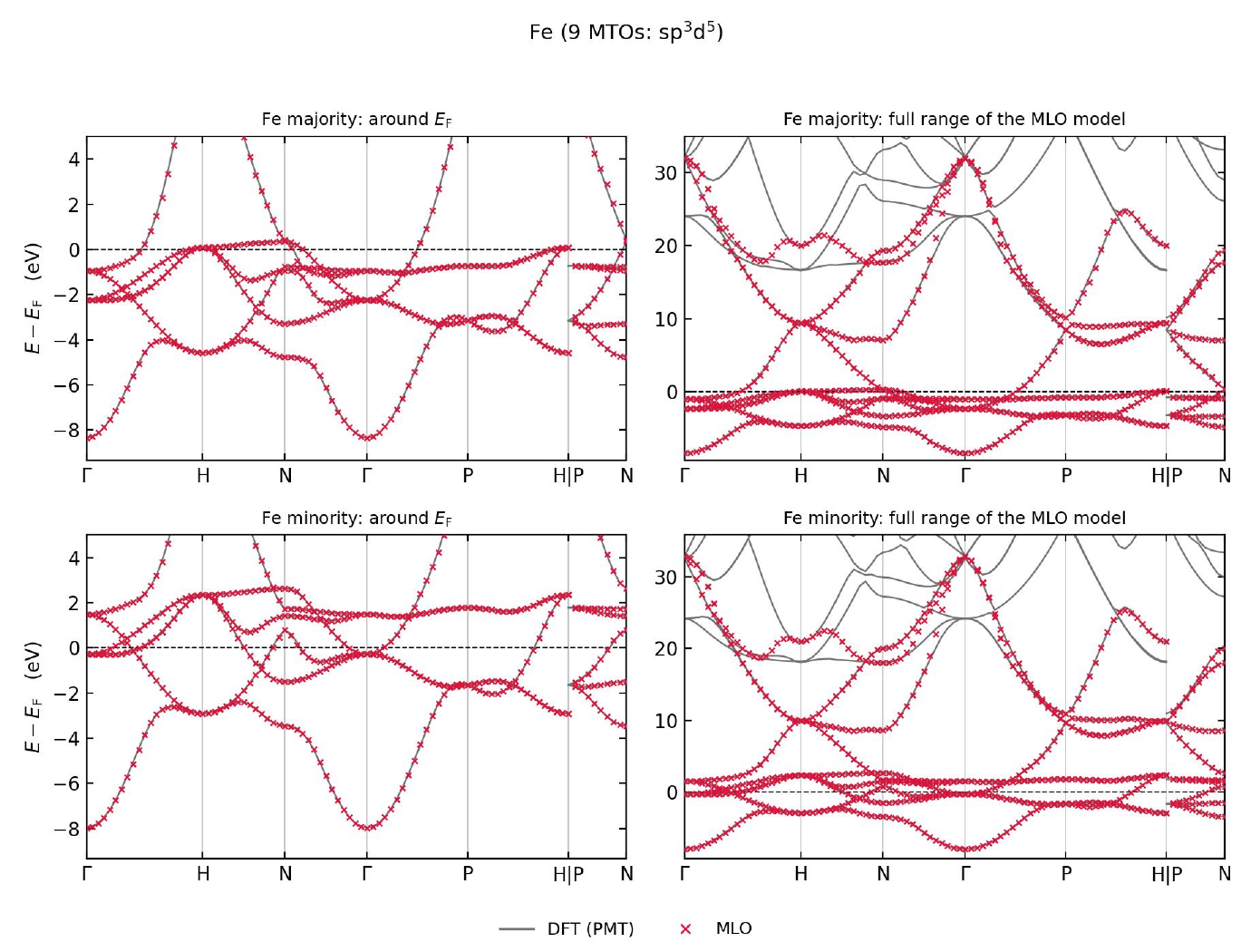}
	\caption{MLO-interpolated bands of BCC Fe (red crosses; nine MTOs, $sp^3d^5$, $\Delta=w=2.0$~eV) superimposed on the scalar-relativistic LDA PMT bands (gray lines, labeled ``DFT'' in the legend) for the majority (top) and minority (bottom) spin channels. Left: region around $E_{\mathrm{F}}$. Right: the full energy range of the MLO model. The flat $d$ bands and the dispersive $sp$ band crossing $E_{\mathrm{F}}$ are reproduced together, and the $sp$ band is followed to the zone boundary at $\sim32$~eV; the two spin channels are reproduced equally well (Table~\ref{tab:mlo_fidelity}).}
	\label{fig:Fe_MLO_app}
\end{figure*}

\subsection{Hamiltonian, overlap, and real-space transformation}
Writing $|F^{\mathrm{MLO}}_{m\kk}\rangle=\sum_i|\psi^{\mathrm{PMT}}_{i\kk}\rangle c_{im,\kk}$ with $c_{im,\kk}=\sum_j A_{ij,\kk}(C^{\mathrm{MTO}\dagger}_{\kk}S^{\mathrm{MTO}}_{\kk})_{jm}$, where $(C^{\mathrm{MTO}\dagger}S^{\mathrm{MTO}})_{jm}=\langle\psi^{\mathrm{MTO}}_{j\kk}|\chi^{\mathrm{MTO}}_{m\kk}\rangle$, and using the $S^{\mathrm{PMT}}$-orthonormality of the PMT eigenstates, the MLO Hamiltonian and overlap at $\kk$ are
\begin{align}
	(H^{\mathrm{MLO}}_{\kk})_{mm'} &= \sum_i c^*_{im,\kk}\,\varepsilon^{\mathrm{PMT}}_{i\kk}\, c_{im',\kk}, \nonumber\\
	(S^{\mathrm{MLO}}_{\kk})_{mm'} &= \sum_i c^*_{im,\kk}\, c_{im',\kk}. \label{eq:mlo_hs}
\end{align}
These are symmetrized over the little group of $\kk$, transported to the full $k$-mesh by the space-group operations, and Fourier transformed to give the real-space matrices $H^{\RR}_{ij}$, $S^{\RR}_{ij}$ that enter the Bloch sum~(\ref{eq:bloch_sum}).
Because the MLOs~(\ref{eq:mlo_def}) centered on different sites are not mutually orthogonal, $S^{\RR}_{ij}\neq\delta_{ij}\delta_{\RR,0}$: the MLO basis is non-orthogonal, the origin of the overlap and Pulay-term corrections of Sec.~\ref{subsec:mlo}. The MLO basis is generated in a single pass by projection rather than by iterative maximal localization, and no initial guess, disentanglement window, or per-band selection is required; the full derivation of the non-orthogonal velocity matrix and its verification are given in Secs.~S1--S4~\cite{suppl}. We use these raw MLOs rather than the L\"owdin-orthonormalized MLOs that are the default in ecalj.

\subsection{Fidelity of the MLO model: Si and Fe}
Figures~\ref{fig:Si_MLO_app} and \ref{fig:Fe_MLO_app} compare the MLO-interpolated bands (red crosses) with the first-principles PMT bands (gray lines) for Si and BCC Fe, both constructed with the default $\Delta=w=2.0$~eV.
For each system, the left panels show the region around $E_{\mathrm{F}}$ and the right panels the full energy range over which the MLO model extends.
Since the model has only $N_{\mathrm{MLO}}$ bands, it must depart from the first-principles bands at high energy; the right panels show that this departure is smooth, without ringing or spurious crossings, up to about $29$~eV for Si and $32$~eV for Fe.
For Si (QSGW, $18$ MTOs: $sp^3d^5$ on each of the two atoms), the valence bands and the conduction bands up to $+5$~eV coincide with the reference, including the dispersive conduction states at $\Gamma$.
For Fe (nine MTOs, $sp^3d^5$), the flat $d$ bands near $E_{\mathrm{F}}$ and the strongly dispersive $sp$ band threading them are reproduced simultaneously for both spin channels, and the $sp$ band is followed to the zone boundary at $\sim32$~eV; the errors of the majority and minority channels are comparable, so no spin bias is introduced (Table~\ref{tab:mlo_fidelity}).
The QSGW$+$SOC counterpart for Fe is shown in Fig.~\ref{fig:Fe_MLO}.

Table~\ref{tab:mlo_fidelity} quantifies the agreement. The band-energy errors are root-mean-square deviations of the MLO bands from the PMT bands along the symmetry path after an order-preserving assignment of the levels, evaluated in the window from $\mathrm{VBM}-2$ to $\mathrm{CBM}+2$~eV ($E_{\mathrm{F}}\pm2$~eV for metals), $\delta E_{\mathrm{win}}$, and on the occupied side from $E_{\mathrm{F}}-12$ to $E_{\mathrm{F}}-2$~eV, $\delta E_{\mathrm{occ}}$; $\delta v/v$ is the relative error of the band slope along the path within the window, and for the insulator we also list the band-gap error $\delta E_{\mathrm{gap}}$ and the ratio $m^*_{\mathrm{MLO}}/m^*_{\mathrm{ref}}$ of the band-edge effective masses.
The Si values depend on the construction $k$-mesh: the $6^3$ mesh used for Fig.~\ref{fig:Si_MLO_app} carries interpolation noise in the gap and the mass, which disappears on the $8^3$ mesh.
For Fe, the windowed error is about $20$~meV, and the construction applied on top of QSGW$+$SOC with the settings of Sec.~\ref{subsec:comp} gives the meV-scale fidelity near $E_{\mathrm{F}}$ documented in Fig.~\ref{fig:Fe_MLO}.
Over a wider test set of materials distributed with the ecalj package~\cite{ecalj} (such as C, Cu, Fe, SrTiO$_3$, NiO, Si, GaAs, FeCo, RuO$_2$, and Cr-doped Al$_2$O$_3$) the same defaults give $\delta E_{\mathrm{win}}$, $\delta E_{\mathrm{occ}}$, and $\delta v/v$ of $16$~meV, $8$~meV, and $0.03$ on average.

\begin{table}[tbp]
	\caption{Fidelity of the MLO model with the default $\Delta=w=2.0$~eV. $\delta E_{\mathrm{win}}$ and $\delta E_{\mathrm{occ}}$ are rms band-energy errors (meV) in the window $\mathrm{VBM}-2$ to $\mathrm{CBM}+2$~eV ($E_{\mathrm{F}}\pm2$~eV for Fe) and in the occupied range $E_{\mathrm{F}}-12$ to $E_{\mathrm{F}}-2$~eV; $\delta v/v$ is the relative slope error; $\delta E_{\mathrm{gap}}$ (meV) and $m^*_{\mathrm{MLO}}/m^*_{\mathrm{ref}}$ are given for the insulator only. The Si reference is QSGW, the Fe reference is scalar-relativistic LDA; the construction $k$-mesh is given in parentheses.}
	\label{tab:mlo_fidelity}
	\begin{ruledtabular}
	\begin{tabular}{lrrrrr}
		System & $\delta E_{\mathrm{win}}$ & $\delta E_{\mathrm{occ}}$ & $\delta v/v$ & $\delta E_{\mathrm{gap}}$ & $m^*_{\mathrm{MLO}}/m^*_{\mathrm{ref}}$ \\
		\hline
		Si ($6^3$)          & 20.0 & 9.7  & 0.019 & $+38$ & 1.41 \\
		Si ($8^3$)          & 7.1  & 3.2  & 0.006 & $+3$  & 1.03 \\
		Fe majority ($8^3$) & 19.8 & 12.9 & 0.057 & --    & --   \\
		Fe minority ($8^3$) & 17.1 & 18.4 & 0.034 & --    & --   \\
	\end{tabular}
	\end{ruledtabular}
\end{table}


\clearpage
\onecolumngrid


\section*{Supplementary material}

# Supplemental Material: *Ab initio* calculations of the intrinsic anomalous Hall and Nernst conductivities for itinerant ferromagnets based on quasiparticle self-consistent $GW$ method


Harutaka Saito,[1,*] Takao Kotani,[2] Yoshio Miura,[3,4] Masao Obata,[5] and Kazunori Sato[1,6,7]

[1]*Division of Materials and Manufacturing Science, Graduate School of Engineering, The University of Osaka, 2-1 Yamadaoka, Suita, Osaka 565-0871, Japan*

[2]*AI for Materials Innovation Hub, Institute for Advanced Study, Kyoto University, Sakyo-ku, Kyoto 606-8501, Japan*

[3]*Faculty of Electrical Engineering and Electronics, Kyoto Institute of Technology, Matsugasaki, Sakyo-ku, Kyoto 606-8585, Japan*

[4]*Research Center for Magnetic and Spintronic Materials, National Institute for Materials Science (NIMS), 1-2-1 Sengen, Tsukuba, Ibaraki 305-0047, Japan*

[5]*Graduate School of Natural Science and Technology, Kanazawa University, Kanazawa, Ishikawa 920-1192, Japan*

[6]*Center for Spintronics Research Network (CSRN), The University of Osaka, 1-3 Machikaneyama, Toyonaka, Osaka 560-8531, Japan*

[7]*Spintronics Research Network Division, Institute for Open and Transdisciplinary Research Initiatives (OTRI), The University of Osaka, Toyonaka, Osaka 560-8531, Japan*

This Supplemental Material provides the theoretical and numerical details of the non-orthogonal muffin-tin localized orbital (MLO) Berry-curvature calculation used in the main text, together with additional results that support its discussion. Sections S1–S5 concern the method: the velocity matrix in the non-orthogonal basis (Sec. S1), the fidelity of the MLO interpolation for Co, Ni, and the $\mathrm{Fe}_3X$ ferromagnets (Sec. S2), the four numerical back-ends and their mutual consistency (Sec. S3), the Brillouin-zone integration and $k$-mesh convergence (Sec. S4), and the comparison of the GGA AHC and ANC of $\mathrm{Fe_3Ga}$ with other codes (Sec. S5). Sections S6–S13 present additional results: the Berry-curvature maps of the elemental ferromagnets (Sec. S6), the density of states and orbital-projected band structures of the $\mathrm{Fe}_3X$ ferromagnets (Sec. S7), the band-resolved Berry curvature of $\mathrm{Fe_3Ga}$ and $\mathrm{Fe_3Al}$ along the high-symmetry path (Sec. S8), the magnetization-direction dependence of the AHC (Sec. S9), the anomalous Hall and Nernst responses of $\mathrm{Fe_3Ge}$ and $\mathrm{Fe_3Si}$ (Sec. S10), a comparison with GGA+$U$ for $\mathrm{Fe_3Ga}$ (Sec. S11), the Berry-curvature suppression away from the $L$ point of $\mathrm{Fe_3Ga}$ (Sec. S12), and the momentum-resolved Berry curvature at the QSGW AHC peak ($E = E_{\mathrm{F}} - 0.1$ eV) (Sec. S13).

## S1. VELOCITY MATRIX IN THE NON-ORTHOGONAL BASIS

The construction of the localized real-space Hamiltonian $H_{ij}^{\boldsymbol{R}} = \langle \boldsymbol{0}i|\hat{H}|\boldsymbol{R}j\rangle$ and overlap $S_{ij}^{\boldsymbol{R}} = \langle \boldsymbol{0}i|\boldsymbol{R}j\rangle$ from the PMT basis is given in Appendix A of the main text; we take them as the starting point here. Two features of the MLO basis make the velocity non-trivial: it is non-orthogonal ($S \neq \mathbb{1}$), so $S$ must be inserted wherever an inner product is taken; and the cell-periodic Bloch basis functions depend on $\boldsymbol{k}$, so a $\boldsymbol{k}$-derivative picks up a contribution from the moving basis, i.e., a position-operator term.

*a. Bloch sums (Convention I).* As in Sec. II C of the main text, the Bloch sums are referred to the actual bond vector $\boldsymbol{d}_{ij}^{\boldsymbol{R}} = \boldsymbol{R} + \boldsymbol{\tau}_j - \boldsymbol{\tau}_i$ between orbital $i$ at $\boldsymbol{\tau}_i$ and orbital $j$ at $\boldsymbol{R} + \boldsymbol{\tau}_j$,

$$(H_{\boldsymbol{k}})_{ij} = \sum_{\boldsymbol{R}} H_{ij}^{\boldsymbol{R}}\, e^{i2\pi \boldsymbol{k}\cdot\boldsymbol{d}_{ij}^{\boldsymbol{R}}}, \qquad (S_{\boldsymbol{k}})_{ij} = \sum_{\boldsymbol{R}} S_{ij}^{\boldsymbol{R}}\, e^{i2\pi \boldsymbol{k}\cdot\boldsymbol{d}_{ij}^{\boldsymbol{R}}}, \tag{S1}$$

which corresponds to the cell-periodic basis $|\tilde{\chi}_{j\boldsymbol{k}}\rangle = \sum_{\boldsymbol{R}} e^{-i\boldsymbol{k}\cdot(\boldsymbol{r}-\boldsymbol{R}-\boldsymbol{\tau}_j)}|\boldsymbol{R}j\rangle$ (Convention I; $\boldsymbol{k}$ in units of $2\pi/a$ in the phases). The lattice convention (Convention II) uses $\boldsymbol{R}$ instead

[*] Present address: Department of Physics, School of Science, Institute of Science Tokyo, 2-12-1 Ookayama, Meguro-ku, Tokyo 152-8551, Japan

of $\boldsymbol{d}_{ij}^{\boldsymbol{R}}$ in the phase; it is related to Convention I by the diagonal unitary $(D_{\boldsymbol{k}})_{ii} = e^{i2\pi\boldsymbol{k}\cdot\boldsymbol{\tau}_i}$, $H_{\boldsymbol{k}}^{\mathrm{I}} = D_{\boldsymbol{k}}^{\dagger} H_{\boldsymbol{k}}^{\mathrm{II}} D_{\boldsymbol{k}}$, $C_{n\boldsymbol{k}}^{\mathrm{I}} = D_{\boldsymbol{k}}^{\dagger} C_{n\boldsymbol{k}}^{\mathrm{II}}$, with identical eigenvalues, and the two coincide for a single atom per cell at the origin. The Bloch eigenstates $|u_{n\boldsymbol{k}}\rangle = \sum_j (C_{n\boldsymbol{k}})_j |\tilde{\chi}_{j\boldsymbol{k}}\rangle$ satisfy the generalized eigenvalue problem (GEVP) and generalized orthonormality

$$H_{\boldsymbol{k}} C_{n\boldsymbol{k}} = \varepsilon_{n\boldsymbol{k}} S_{\boldsymbol{k}} C_{n\boldsymbol{k}}, \qquad C_{m\boldsymbol{k}}^{\dagger} S_{\boldsymbol{k}} C_{n\boldsymbol{k}} = \delta_{mn}. \tag{S2}$$

*b. Exact velocity matrix.* The velocity is $\boldsymbol{v} = (i/\hbar)[\hat{H}, \boldsymbol{r}]$, i.e., $(1/\hbar)\partial_{\boldsymbol{k}} H_{\boldsymbol{k}}$ in the Bloch representation; it is not $\boldsymbol{p}/m_e$, because $\hat{H}$ contains the non-local QSGW exchange–correlation potential and the SOC (Sec. II A of the main text). For the MLO model Hamiltonian, whose action is closed within the span of $\{|\tilde{\chi}_{j\boldsymbol{k}}\rangle\}$, the matrix of $\partial_\alpha H_{\boldsymbol{k}}$ ($\partial_\alpha \equiv \partial/\partial k_\alpha$) between eigenstates follows from differentiating $\langle\tilde{\chi}_{i\boldsymbol{k}}|H_{\boldsymbol{k}}|\tilde{\chi}_{j\boldsymbol{k}}\rangle$ and removing the basis-derivative pieces $\langle\partial_\alpha\tilde{\chi}_i|H|\tilde{\chi}_j\rangle$ and $\langle\tilde{\chi}_i|H|\partial_\alpha\tilde{\chi}_j\rangle$, which, sandwiched between $C_{n\boldsymbol{k}}^{\dagger}$ and $C_{m\boldsymbol{k}}$, become $\varepsilon_m$ and $\varepsilon_n$ times basis overlaps. Using $\partial_\alpha S_{\boldsymbol{k}} = Y_{\boldsymbol{k}}^{\alpha} + Y_{\boldsymbol{k}}^{\alpha\dagger}$ with $(Y_{\boldsymbol{k}}^{\alpha})_{ij} = \langle\tilde{\chi}_{i\boldsymbol{k}}|\partial_\alpha\tilde{\chi}_{j\boldsymbol{k}}\rangle$, one obtains

$$v_{\alpha\boldsymbol{k}}^{nm} = \frac{1}{\hbar}\Big[C_{n\boldsymbol{k}}^{\dagger}\big(\partial_\alpha H_{\boldsymbol{k}} - \varepsilon_{n\boldsymbol{k}}\,\partial_\alpha S_{\boldsymbol{k}}\big)C_{m\boldsymbol{k}} + i(\varepsilon_{n\boldsymbol{k}} - \varepsilon_{m\boldsymbol{k}})\,C_{n\boldsymbol{k}}^{\dagger} X_{\boldsymbol{k}}^{\alpha} C_{m\boldsymbol{k}}\Big], \tag{S3}$$

where $X_{\boldsymbol{k}}^{\alpha} \equiv -iY_{\boldsymbol{k}}^{\alpha\dagger}$ is the Bloch sum of the position matrix measured from the center of the bra orbital,

$$(X_{\boldsymbol{k}}^{\alpha})_{ij} = \sum_{\boldsymbol{R}} e^{i2\pi\boldsymbol{k}\cdot\boldsymbol{d}_{ij}^{\boldsymbol{R}}} \langle\boldsymbol{0}i|\, r_\alpha - \tau_{i,\alpha}\, |\boldsymbol{R}j\rangle. \tag{S4}$$

Equation (S3) is Hermitian and satisfies $v_{\alpha\boldsymbol{k}}^{nm} = (i/\hbar)(\varepsilon_{n\boldsymbol{k}} - \varepsilon_{m\boldsymbol{k}})A_{nm,\boldsymbol{k}}^{\alpha}$ $(m \neq n)$ with the full covariant Berry connection $A_{nm,\boldsymbol{k}}^{\alpha} = i\langle u_{n\boldsymbol{k}}|\partial_\alpha u_{m\boldsymbol{k}}\rangle = i\,C_{n\boldsymbol{k}}^{\dagger} S_{\boldsymbol{k}} \partial_\alpha C_{m\boldsymbol{k}} + i\,C_{n\boldsymbol{k}}^{\dagger} Y_{\boldsymbol{k}}^{\alpha} C_{m\boldsymbol{k}}$; the coefficient derivative $\partial_\alpha C_{m\boldsymbol{k}}$ is eliminated with the differentiated GEVP,

$$(\varepsilon_{m\boldsymbol{k}} - \varepsilon_{n\boldsymbol{k}})\,C_{n\boldsymbol{k}}^{\dagger} S_{\boldsymbol{k}}\,\partial_\alpha C_{m\boldsymbol{k}} = C_{n\boldsymbol{k}}^{\dagger}(\partial_\alpha H_{\boldsymbol{k}} - \varepsilon_{m\boldsymbol{k}}\,\partial_\alpha S_{\boldsymbol{k}})\,C_{m\boldsymbol{k}} \quad (m \neq n). \tag{S5}$$

*c. Midpoint approximation and the symmetric velocity (default).* The position matrix (S4) is approximated by the midpoint of the two orbital centers, $\langle\boldsymbol{0}i|\boldsymbol{r}|\boldsymbol{R}j\rangle \simeq \frac{1}{2}(\boldsymbol{\tau}_i + \boldsymbol{R} + \boldsymbol{\tau}_j)S_{ij}^{\boldsymbol{R}}$, i.e., $\langle\boldsymbol{0}i|\boldsymbol{r} - \boldsymbol{\tau}_i|\boldsymbol{R}j\rangle \simeq \frac{1}{2}\boldsymbol{d}_{ij}^{\boldsymbol{R}} S_{ij}^{\boldsymbol{R}}$; this neglects the intra-atomic dipole matrix elements (e.g., $\langle s|x|p_x\rangle$ on one site), as in standard tight-binding schemes [1–3]. Because the Convention-I derivative of Eq. (S1) is $\partial_\alpha(S_{\boldsymbol{k}})_{ij} = \sum_{\boldsymbol{R}} i\,d_{ij,\alpha}^{\boldsymbol{R}} S_{ij}^{\boldsymbol{R}} e^{i2\pi\boldsymbol{k}\cdot\boldsymbol{d}_{ij}^{\boldsymbol{R}}}$, the midpoint approximation gives exactly

$$X_{\boldsymbol{k}}^{\alpha} \simeq -\frac{i}{2}\,\partial_\alpha S_{\boldsymbol{k}}, \tag{S6}$$

and Eq. (S3) becomes the symmetric velocity

$$v_{\alpha\boldsymbol{k}}^{nm} = \frac{1}{\hbar} C_{n\boldsymbol{k}}^{\dagger} \left[ \partial_\alpha H_{\boldsymbol{k}} - \tfrac{1}{2} (\varepsilon_{n\boldsymbol{k}} + \varepsilon_{m\boldsymbol{k}}) \, \partial_\alpha S_{\boldsymbol{k}} \right] C_{m\boldsymbol{k}}, \tag{S7}$$

which is used throughout this work (the default of the code for the AHC). It is Hermitian, so $-2\,\mathrm{Im}[v_\alpha^{nm} v_\beta^{mn}]$ is a proper curvature kernel, and on the diagonal ($m = n$) it reduces to the generalized Hellmann–Feynman group velocity $v_{\alpha\boldsymbol{k}}^{nn} = (1/\hbar)\partial_\alpha \varepsilon_{n\boldsymbol{k}}$. The equivalence between Eqs. (S3)+(S6) and Eq. (S7) holds only with the Convention-I phase: the same symmetric expression evaluated with Convention-II matrices lacks the $\boldsymbol{\tau}$ part of the midpoint position term [the transformation $D_{\boldsymbol{k}}$ generates the extra term $\frac{i}{2}(\varepsilon_n - \varepsilon_m) C_n^\dagger (TS + ST) C_m$ with $T = \mathrm{diag}(\boldsymbol{\tau}_i)$], which matters in multi-atom cells (HCP Co, $D0_3$ $Fe_3X$) and vanishes for BCC Fe and FCC Ni.

Table S1 summarizes the modifications relative to the orthonormal case.

TABLE S1. Velocity-matrix ingredients in an orthonormal versus a non-orthogonal (MLO) basis, with $\partial_\alpha \equiv \partial/\partial k_\alpha$ acting on the Convention-I matrices of Eq. (S1), $\bar{\varepsilon}_{nm} \equiv \frac{1}{2}(\varepsilon_n + \varepsilon_m)$, and $\Delta_{nm} \equiv \varepsilon_n - \varepsilon_m$. The exact velocity (S3) contains the position matrix $X$ of Eq. (S4); with the midpoint approximation (S6) it becomes the symmetric velocity (S7) (default).

| Quantity | Orthonormal | Non-orthogonal MLO |
| --- | --- | --- |
| Normalization | $C_m^\dagger C_n = \delta_{mn}$ | $C_m^\dagger S C_n = \delta_{mn}$ |
| Inner product | $C_m^\dagger C_n$ | $C_m^\dagger S C_n$ |
| Berry conn. $A_{nm}^\alpha$ | $i\, C_n^\dagger (\partial_\alpha C_m + Y^\alpha C_m)$ | $i\, C_n^\dagger (S\, \partial_\alpha C_m + Y^\alpha C_m)$ |
| $\hbar v_\alpha^{nm}$ (exact) | $C_n^\dagger (\partial_\alpha H + i\Delta_{nm} X^\alpha) C_m$ | $C_n^\dagger (\partial_\alpha H - \varepsilon_n \partial_\alpha S + i\Delta_{nm} X^\alpha) C_m$ |
| $\hbar v_\alpha^{nm}$ (sym., default) | $C_n^\dagger (\partial_\alpha H) C_m$ | $C_n^\dagger (\partial_\alpha H - \bar{\varepsilon}_{nm} \partial_\alpha S) C_m$ |

The residual per-band $U(1)$ phase $C_{n\boldsymbol{k}} \to e^{i\phi_{n\boldsymbol{k}}} C_{n\boldsymbol{k}}$ preserves $C_m^\dagger S C_n = \delta_{mn}$. Under the $U(1)$ transformation, the interband velocity transforms covariantly, $v_\alpha^{nm} \to e^{-i(\phi_n - \phi_m)} v_\alpha^{nm}$, so the bilinear $v_\alpha^{nm} v_\beta^{mn}$, and hence the Berry curvature

$$\Omega_{n\boldsymbol{k}}^{\alpha\beta} = -2\hbar^2 \, \mathrm{Im} \sum_{m \neq n} \frac{v_{\alpha\boldsymbol{k}}^{nm} \, v_{\beta\boldsymbol{k}}^{mn}}{(\varepsilon_{n\boldsymbol{k}} - \varepsilon_{m\boldsymbol{k}})^2}, \tag{S8}$$

are gauge invariant. The AHC calculations of the main text use the analytic Convention-I derivative (Sec. S3) with the symmetric velocity (S7); the finite-difference, shell finite-difference, and Wilson-loop back-ends of Sec. S3 operate on the Convention-II matrices and serve as cross-checks.

## S2. FIDELITY OF THE MLO INTERPOLATION

Figure 1 of the main text demonstrates that the MLO model reproduces the all-electron PMT band structure of BCC Fe over the full energy window relevant to the transport. Figure S1 extends this verification to the remaining systems studied here: the elemental ferromagnets (a) HCP Co and (b) FCC Ni, and the $D0_3$ iron-based ferromagnets (c) $Fe_3Ga$, (d) $Fe_3Ge$, (e) $Fe_3Al$, and (f) $Fe_3Si$. In every case, the MLO-interpolated bands (red crosses) reproduce the QSGW+SOC all-electron bands (blue lines) precisely throughout the $\pm 2$ eV window around $E_{\mathrm{F}}$ that dominates the Berry-curvature integral, including the dense $d$-derived bands and the spin–orbit-split avoided crossings—and, for the $Fe_3X$ compounds, the near-$E_{\mathrm{F}}$ nodal-web crossings that generate the anomalous Hall and Nernst response. This confirms that the Fermi-distribution-weighted projection of Appendix A of the main text yields a correct and transferable real-space Hamiltonian for all the itinerant ferromagnets considered, so that the computed $\sigma_{\alpha\beta}(E)$ reflects the underlying electronic structure rather than any interpolation artifact.

## S3. NUMERICAL BACK-ENDS

Four independent back-ends for $\partial H/\partial k$ and $\partial S/\partial k$ (and hence $\sigma_{\alpha\beta}$) are implemented as mutual cross-checks.

*a. Analytical derivative (default).* Because the $\boldsymbol{k}$ dependence of the Convention-I Bloch sum (S1) enters only through $e^{i2\pi \boldsymbol{k}\cdot\boldsymbol{d}_{ij}^{\boldsymbol{R}}}$, the derivative is analytic,

$$\frac{\partial (H_{\boldsymbol{k}})_{ij}}{\partial k_\alpha} = \sum_{\boldsymbol{R}} H_{ij}^{\boldsymbol{R}} \left( i\, d_{ij,\alpha}^{\boldsymbol{R},\mathrm{cart}} \right) e^{i2\pi \boldsymbol{k}\cdot\boldsymbol{d}_{ij}^{\boldsymbol{R}}}, \tag{S9}$$

with $\boldsymbol{d}_{ij}^{\boldsymbol{R},\mathrm{cart}} = a(\boldsymbol{R} + \boldsymbol{\tau}_j - \boldsymbol{\tau}_i)$ the Cartesian bond vector (identically for $\partial S/\partial k_\alpha$); inserted into the symmetric velocity (S7), the chain $H^{\boldsymbol{R}} \to \partial_k H \to v_\alpha^{nm} \to \Omega_n^{\alpha\beta} \to \sigma_{\alpha\beta}$ is exact apart from the midpoint approximation of Sec. S1 and the finite range of the stored $\{\boldsymbol{R}\}$. In the

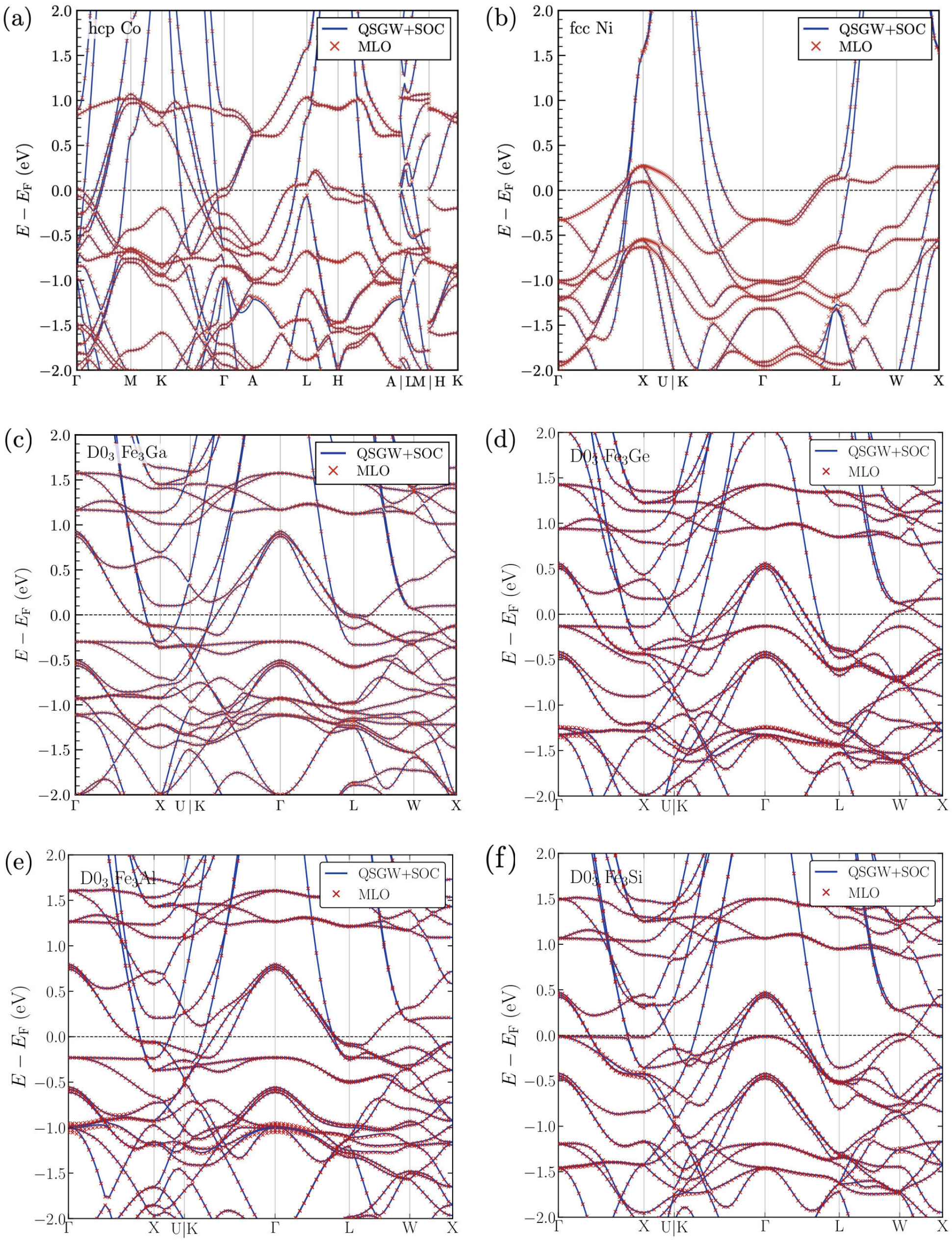


FIG. S1. Verification of the MLO model construction for the elemental ferromagnets (a) HCP Co and (b) FCC Ni, and the $D0_3$ ferromagnets (c) $Fe_3Ga$, (d) $Fe_3Ge$, (e) $Fe_3Al$, and (f) $Fe_3Si$: the MLO-interpolated bands (red crosses) superposed on the QSGW all-electron band structure with spin–orbit coupling (QSGW+SOC, blue lines). In every system, the MLO basis reproduces the all-electron bands over the $\pm 2$ eV window around $E_F$ relevant to the AHC and ANC. (BCC Fe is shown in Fig. 1 of the main text.)

code, the Bloch sums over the dense AHC mesh are evaluated by FFT.

b. *Finite-difference velocity.* $\partial_\alpha H$, $\partial_\alpha S$ are replaced by Cartesian central differences $[H(\boldsymbol{k} + \delta\hat{e}_\alpha) - H(\boldsymbol{k} - \delta\hat{e}_\alpha)]/2\delta$ with step $\delta$ (default $10^{-3}$ in fractional-$k$ units).

c. *Marzari–Vanderbilt shell finite difference.* A shell-FD [5], $\partial_\alpha H \approx \sum_{\boldsymbol{b}} w_{\boldsymbol{b}} b_\alpha [H(\boldsymbol{k} + \boldsymbol{b}) - H(\boldsymbol{k})]$ with $\sum_{\boldsymbol{b}} w_{\boldsymbol{b}} b_\alpha b_\beta = \delta_{\alpha\beta}$, drawing $\{\boldsymbol{b}\}$ from the nearest-neighbor shell of the Bravais lattice.

d. *Wilson loop by Fukui–Hatsugai–Suzuki (FHS).* For a discretized plaquette with corners $\boldsymbol{k}_1 \to \boldsymbol{k}_2 \to \boldsymbol{k}_3 \to \boldsymbol{k}_4 \to \boldsymbol{k}_1$, the curvature is extracted from the $U(1)$ link product [6]

$$\Omega_{n\boldsymbol{k}}^{\alpha\beta}\, \delta k_\alpha \delta k_\beta = -\mathrm{Im}\, \ln[U_n(\boldsymbol{k}_1 \to \boldsymbol{k}_2) U_n(\boldsymbol{k}_2 \to \boldsymbol{k}_3) U_n(\boldsymbol{k}_3 \to \boldsymbol{k}_4) U_n(\boldsymbol{k}_4 \to \boldsymbol{k}_1)]\,, \tag{S10}$$

with $U_n(\boldsymbol{k} \to \boldsymbol{k}') = \langle u_{n\boldsymbol{k}}|S(\boldsymbol{k}')|u_{n\boldsymbol{k}'}\rangle/|\cdots|$. This is gauge invariant by construction and uses no velocity operator, so agreement with the velocity-based back-ends certifies the velocity construction itself.

Because the velocity back-ends differ only in how the velocity is taken, their agreement on a common $k$-mesh is the most stringent test of the non-orthogonal velocity (S7). For BCC Fe on a converged $500^3$ mesh ($\eta = 5$ meV) the analytic derivative, finite-difference-velocity, and Marzari shell-FD velocities agree to within 0.02% at $E_{\mathrm{F}}$ (Table S2, Fig. S2); because the analytic $\partial S/\partial k$, the finite-difference $\partial S/\partial k$, and no $\partial S/\partial k$ at all (Wilson loop) all give the same $\sigma_{xy}$ to within their discretization errors, this directly certifies the non-orthogonal velocity. The +2.6% offset of the FHS Wilson value is the expected plaquette-discretization error of that scheme (S10), not a velocity effect. For multi-atom cells with site positions $\boldsymbol{\tau} \neq 0$ (such as the $D0_3$ $Fe_3X$ ferromagnets), the same analytical/finite-difference agreement holds, confirming that the analytic derivative (S9) reproduces the exact derivative of the Convention-I Bloch sum with no missing $\boldsymbol{\tau}$-dependent term. Figure S2 shows the full energy-resolved $\sigma_{xy}(E)$ underlying these $E_{\mathrm{F}}$ values and the corresponding ANC $\alpha_{xy}(\mu)$ at 300 K; the curves of the four back-ends remain nearly coincident across the window, the FHS Wilson loop lying slightly above the others in $\sigma_{xy}(E)$ because of its plaquette discretization.

## S4. BRILLOUIN-ZONE INTEGRATION AND CONVERGENCE

The AHC integral is evaluated on a uniform $N_1 \times N_2 \times N_3$ Monkhorst–Pack mesh, set independently of the SCF mesh, with symmetry reduction when compatible. Because the

TABLE S2. Cross-method consistency of the intrinsic AHC $\sigma_{xy}(E_{\mathrm{F}})$ of BCC Fe [GGA, $\boldsymbol{M} \parallel [001]$] on a $500^3$ mesh ($\eta = 5$ meV), for the four back-ends of Fig. S2. $\Delta_{\mathrm{rel}}$ is relative to the analytic derivative value. Units $\Omega^{-1} \cdot \mathrm{cm}^{-1}$.

| Method | $\sigma_{xy}(E_{\mathrm{F}})$ | $\Delta_{\mathrm{rel}}$ |
| --- | ---: | ---: |
| analytic derivative | 755.64 | — |
| fd-velocity | 755.63 | −0.001% |
| Marzari shell-FD | 755.52 | −0.02% |
| FHS Wilson | 775.62 | +2.6% |

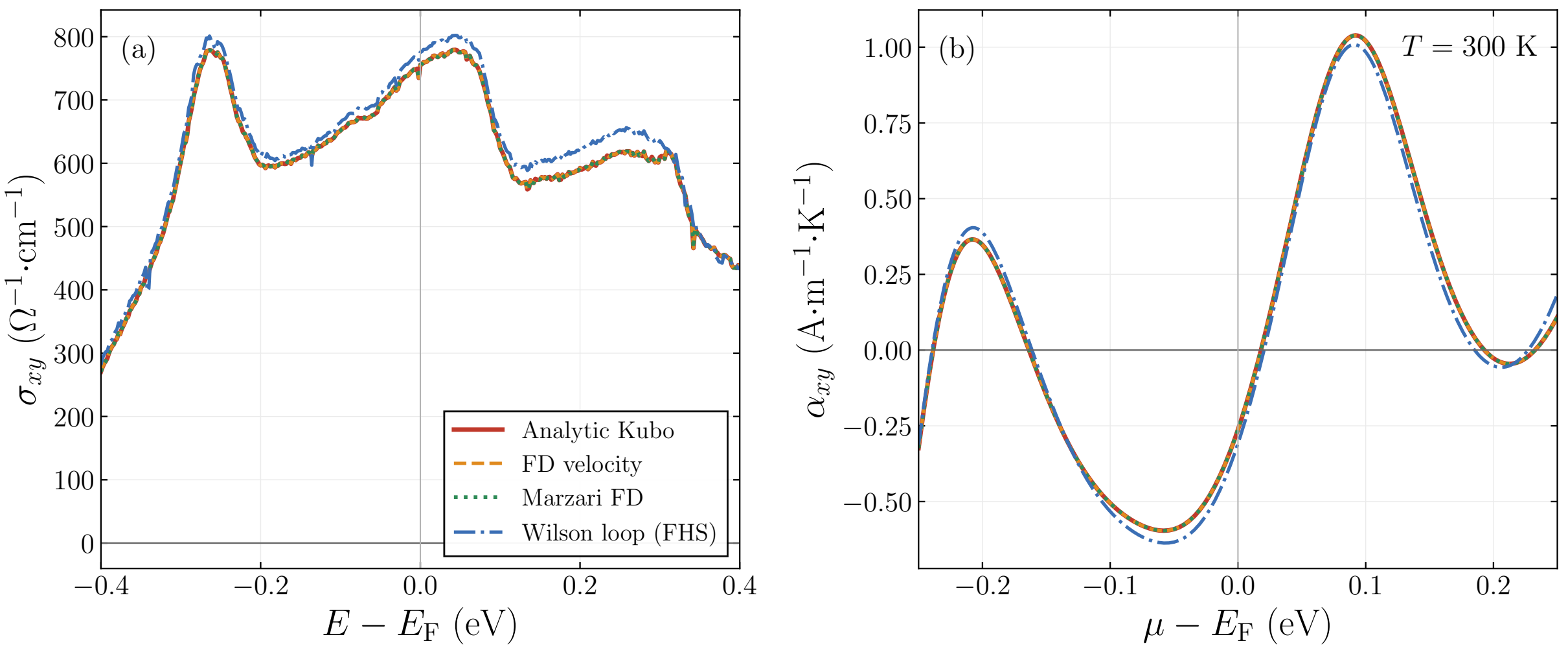


FIG. S2. (a) Energy-resolved anomalous Hall conductivity $\sigma_{xy}(E)$ and (b) anomalous Nernst conductivity $\alpha_{xy}(\mu)$ at $T = 300$ K of BCC Fe [GGA, $\boldsymbol{M} \parallel [001]$] computed on a $500^3$ $k$-mesh ($\eta = 5$ meV, over the irreducible BZ) by four independent numerical back-ends: analytic derivative (symmetric velocity; red solid), finite-difference velocity (orange dashed), Marzari shell finite difference (green dotted), and FHS Wilson loop (blue dash-dotted). The curves nearly coincide; the values of $\sigma_{xy}(E_{\mathrm{F}})$ are listed in Table S2.

integrand is concentrated at avoided crossings and Weyl-like hot spots, the convergence of $\sigma_{\alpha\beta}$ is $O(1/N^2)$ away from such features but only logarithmically fast on the hot spot itself. Figure S3 shows the $k$-mesh convergence for BCC Fe. The AHC at the Fermi level [panel (a)] settles to $\sigma_{xy}(E_{\mathrm{F}}) \simeq 755\ \Omega^{-1} \cdot \mathrm{cm}^{-1}$ within 1% once $N_k^{1/3} \gtrsim 150$, where $N_k$ is

the total number of $k$ points, consistent with the established value $\sim 750\ \Omega^{-1} \cdot \mathrm{cm}^{-1}$ [7]; the full energy-resolved $\sigma_{xy}(E)$ [panel (b)] is likewise mesh-converged over this range except for the sharp hot-spot spikes, which are resolved only by the densest meshes. Crucially, the energy-resolved ANC $\alpha_{xy}(\mu)$ [panel (c)]—which samples the *slope* of $\sigma_{xy}$ and is therefore more $k$-sensitive—is also converged for $N_k^{1/3} \gtrsim 200$, confirming that the ANC reported in the main text is numerically robust. Figure S4 demonstrates the convergence for $\mathrm{Fe_3Ga}$ at both the GGA and QSGW levels: $\sigma_{xy}(E_\mathrm{F})$ settles to $832\ \Omega^{-1} \cdot \mathrm{cm}^{-1}$ (GGA) and $620\ \Omega^{-1} \cdot \mathrm{cm}^{-1}$ (QSGW) within 0.3% and 0.1%, respectively, for $N_k^{1/3} \geq 200$. The Lorentzian regularization $\eta$ in Eq. (13) of the main text cures the formally divergent contribution at exact degeneracies; a small $\eta$ leaves the bulk peaks untouched while smoothing fluctuations as $(\varepsilon_n - \varepsilon_m) \to 0$.

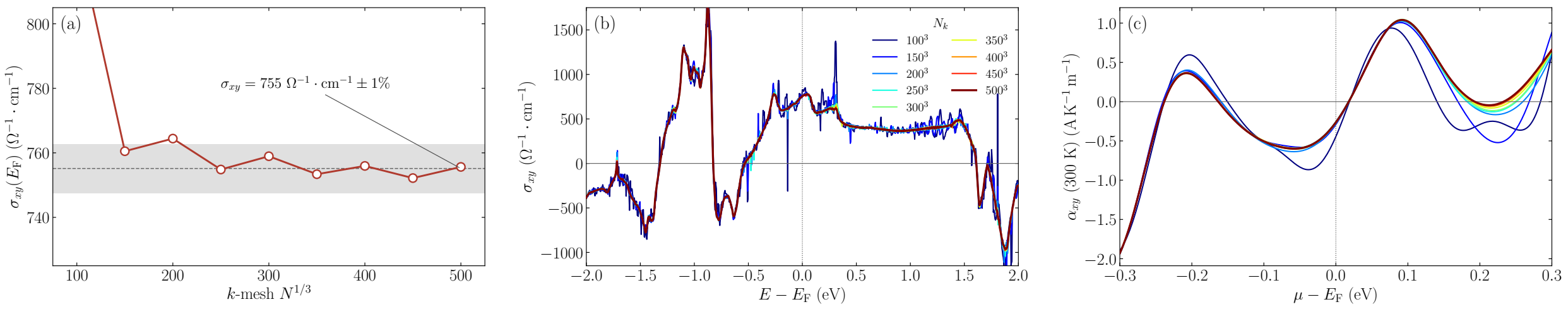


FIG. S3. $k$-mesh convergence of the anomalous Hall and Nernst responses of BCC Fe. (a) $\sigma_{xy}$ at $E_\mathrm{F}$ as a function of the linear mesh size $N_k^{1/3}$, converging to $755\ \Omega^{-1} \cdot \mathrm{cm}^{-1}$ within 1% (shaded band; cf. $\sim 750$ of Ref. [7]). (b) Energy-resolved $\sigma_{xy}(E)$ and (c) energy-resolved ANC $\alpha_{xy}(\mu)$ at $T = 300$ K, for meshes $N_k = 100^3$–$500^3$. The AHC and ANC are converged for $N_k^{1/3} \gtrsim 150$ and 200, respectively; only the sharp hot-spot features of $\sigma_{xy}(E)$ require the densest meshes.

## S5. CROSS-CODE COMPARISON OF THE GGA AHC AND ANC OF $\mathrm{FE_3GA}$

As stated in the main text, the GGA baseline of our MLO implementation reproduces independent all-electron and pseudopotential calculations of the anomalous Hall and Nernst conductivities. Figure S5(a) compares the energy-resolved $\sigma_{xy}(E)$ of $\mathrm{D0_3}$ $\mathrm{Fe_3Ga}$ at the GGA level over a $\pm 0.2$ eV window around $E_\mathrm{F}$ from methodologically distinct codes: our MLO implementation on the full-potential PMT all-electron basis of ecalj at two lattice constants [$a = 5.80$ Å, the experimental value used in the main text, and $a = 5.81$ Å], the full-potential LAPW (Wien2k) calculation of Stejskal *et al.* [8], and the OpenMX calculation of Sakai *et al.* [9] (PMT denotes the mixed LMTO+LAPW basis of ecalj). All curves share

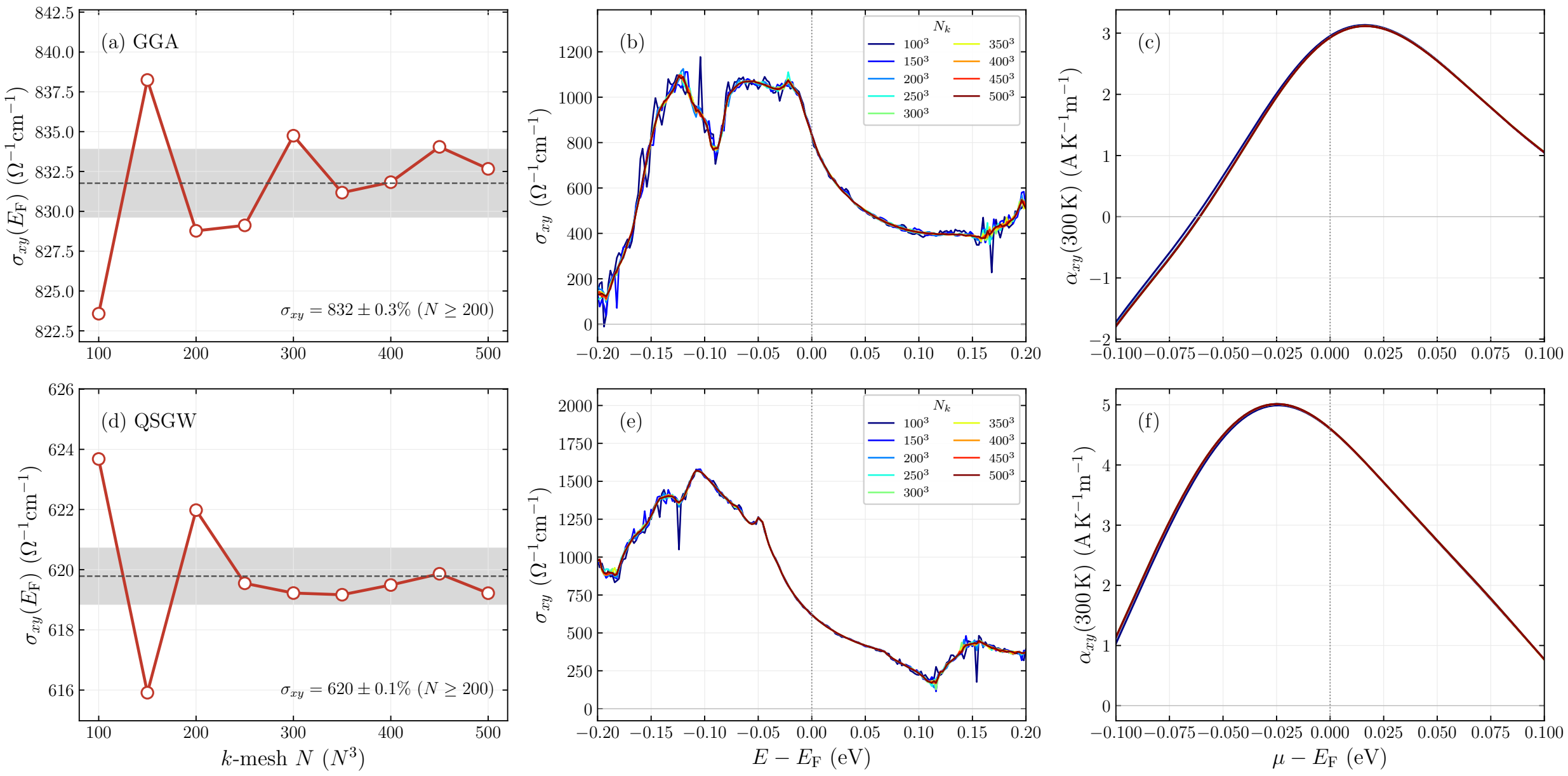


FIG. S4. $k$-mesh convergence for $D0_3$ $Fe_3Ga$ at the GGA [(a)–(c)] and QSGW [(d)–(f)] levels, for meshes $N_k = 100^3$–$500^3$ (color scale). (a),(d) $\sigma_{xy}(E_F)$ as a function of the linear mesh size $N = N_k^{1/3}$, converging to $832\ \Omega^{-1} \cdot \mathrm{cm}^{-1}$ (GGA) within 0.3% and $620\ \Omega^{-1} \cdot \mathrm{cm}^{-1}$ (QSGW) within 0.1% for $N \geq 200$ (shaded bands); (b),(e) energy-resolved AHC $\sigma_{xy}(E)$; (c),(f) energy-resolved ANC $\alpha_{xy}(\mu)$ at $T = 300$ K. The sharp nodal-web spikes of $\sigma_{xy}(E)$ are resolved only by the densest meshes, whereas the thermally convolved $\alpha_{xy}(\mu)$ is essentially converged at all meshes; the $400^3$ mesh used in the main text lies well within the converged regime for $\sigma_{xy}(E_F)$ and $\alpha_{xy}$.

the same double-peaked, steep $\sigma_{xy}(E)$ near $E_F$. The value at $E_F$, however, is strongly lattice-constant dependent: $a = 5.81$ Å gives $\sigma_{xy}(E_F) \approx 1.0 \times 10^3\ \Omega^{-1} \cdot \mathrm{cm}^{-1}$, close to the Wien2k and OpenMX values, whereas $a = 5.80$ Å gives $\approx 0.8 \times 10^3\ \Omega^{-1} \cdot \mathrm{cm}^{-1}$—a $\sim 20\%$ change from a 0.2% contraction, illustrating the extreme Fermi-level sensitivity of the nodal-web response. Figure S5(b) shows the corresponding $\alpha_{xy}(T)$, which agrees across the codes in shape and peak position ($T \approx 250$–$300$ K); because the ANC follows the *slope* of $\sigma_{xy}(E)$ at $E_F$ rather than its value, the $a = 5.80$ Å curve (steeper slope) peaks highest. These comparisons confirm that the MLO-interpolated GGA transport is free of interpolation or basis-set artifacts: the code-to-code and lattice-constant differences reflect the physical sensitivity of the response, not a numerical shortcoming. The same GGA baseline underestimates the measured ANC (main text).

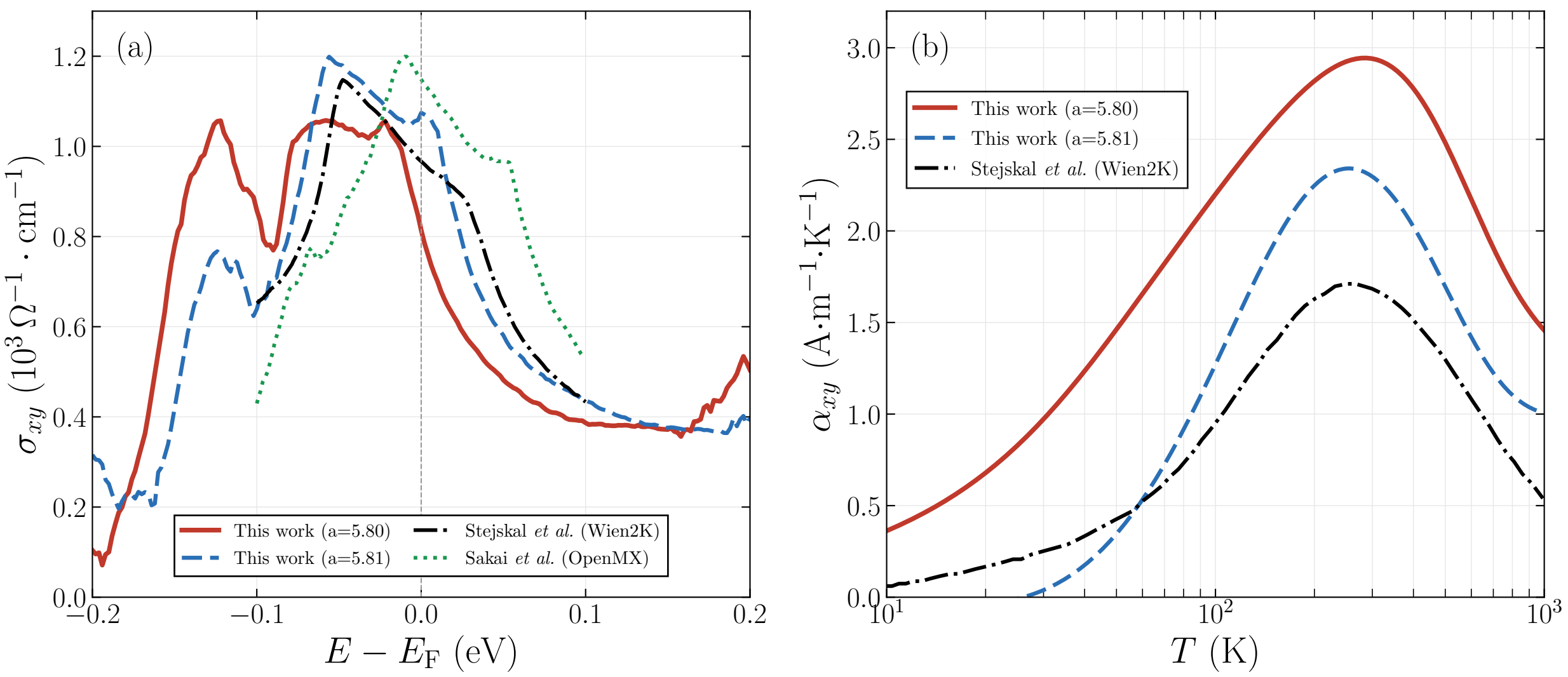


FIG. S5. Cross-code comparison for $D0_3$ $Fe_3Ga$ at the GGA level ($\boldsymbol{M} \parallel [001]$). (a) Energy-resolved anomalous Hall conductivity $\sigma_{xy}(E)$ near $E_F$: this work (MLO on the full-potential PMT basis of ecalj) at $a = 5.80$ Å (red solid) and $a = 5.81$ Å (blue dashed), Stejskal *et al.* (Wien2k) [8] (black dash-dot), and Sakai *et al.* (OpenMX) [9] (green dotted). (b) Temperature dependence of the anomalous Nernst conductivity $\alpha_{xy}(T)$ at $a = 5.80$ (red solid) and 5.81 Å (blue dashed) from this work and from Stejskal *et al.* (Wien2k) [8] (black dash-dot). MLO, muffin-tin localized orbital; PMT, the mixed LMTO+LAPW basis of ecalj. The codes agree on the shape of both quantities; the value at $E_F$ is sensitive to the lattice constant.

# S6. BERRY-CURVATURE MAPS OF THE ELEMENTAL FERROMAGNETS

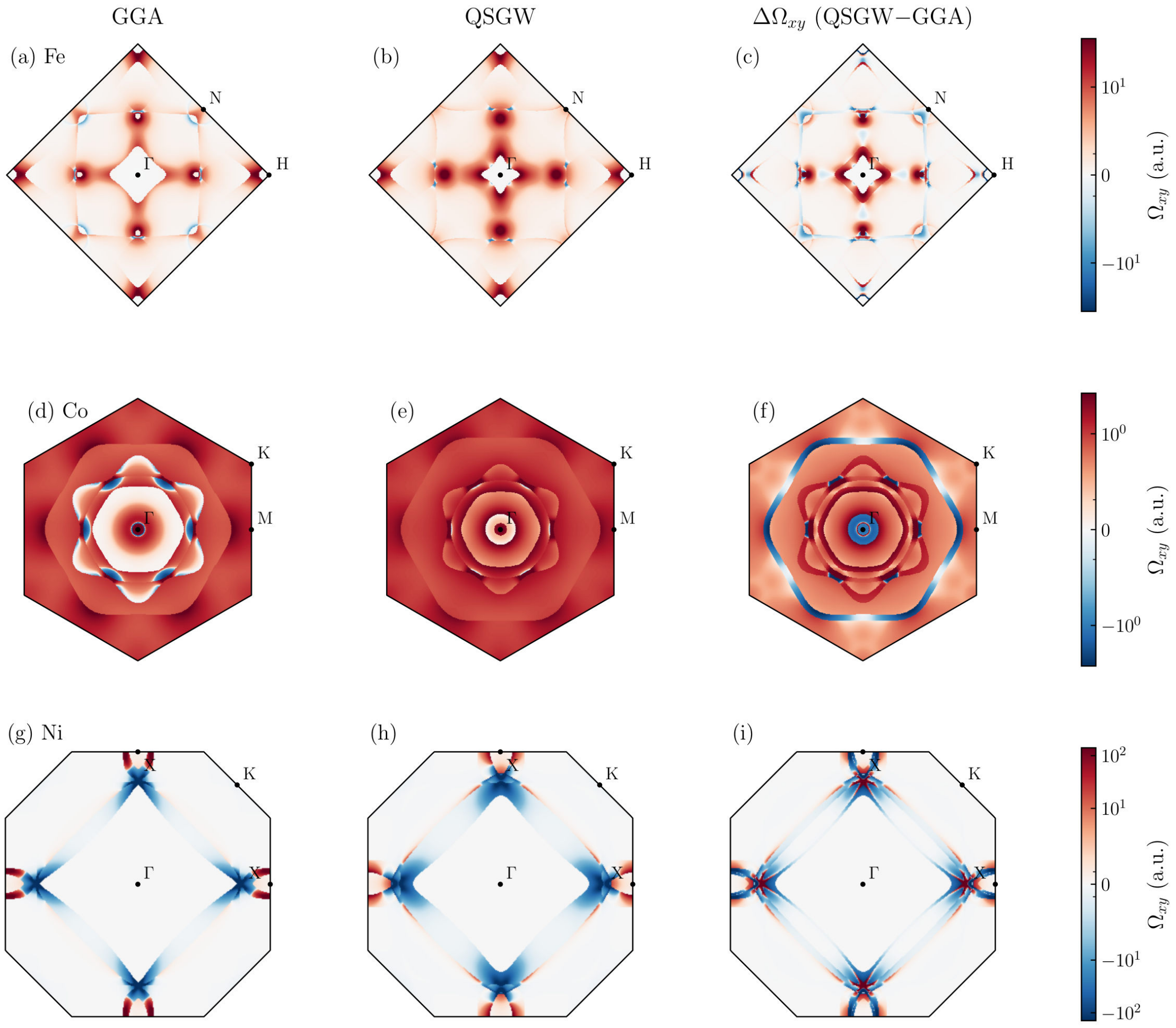


FIG. S6. Momentum-resolved Berry curvature of the occupied states, $\Omega_{xy}(\boldsymbol{k})$, on the $k_z = 0$ plane of the Brillouin zone for (a)–(c) BCC Fe, (d)–(f) HCP Co, and (g)–(i) FCC Ni. Left column: GGA; middle column: QSGW; right column: the difference $\Delta\Omega_{xy} = \Omega_{xy}^{\mathrm{QSGW}} - \Omega_{xy}^{\mathrm{GGA}}$. The color scale (atomic units) is logarithmic and differs between the rows; high-symmetry points are marked in each panel. The curvature is concentrated into narrow filaments and hot spots at spin–orbit-split near-degeneracies, and the difference maps show that the QSGW renormalization displaces and reweights these hot spots rather than altering a smooth background—the microscopic origin of the correlation effect on the AHC and ANC of the elemental ferromagnets.

The main text shows (Sec. III A) that the QSGW correction to the AHC and ANC of BCC Fe, HCP Co, and FCC Ni originates from a repositioning of the Berry-curvature hot spots. Figure S6 makes this explicit, mapping the momentum-resolved Berry curvature $\Omega_{xy}(\boldsymbol{k})$ of

the occupied states over the $k_z = 0$ plane of the Brillouin zone for the three metals, comparing GGA, QSGW, and their difference $\Delta\Omega_{xy} = \Omega_{xy}^{\mathrm{QSGW}} - \Omega_{xy}^{\mathrm{GGA}}$. As anticipated from the Berry-curvature formula, the curvature is not spread uniformly over the zone but concentrated into narrow filaments and hot spots tracing the spin–orbit-gapped near-degeneracies: around $\Gamma$ and along the $\Gamma$–H lines in Fe, on ring-like structures around $\Gamma$ superimposed on a broad positive background in Co, and on the intense X-centered filaments in Ni—note the order-of-magnitude differences between the color scales of the three rows, which mirror the very different magnitudes of $\sigma_{xy}$. The difference maps [(c),(f),(i)] show that the QSGW correction is itself concentrated on those same filaments: paired positive/negative lobes along the hot-spot lines signal filaments that are *displaced* and reweighted by the $d$-band renormalization, rather than a diffuse background change. Because the AHC is the BZ integral of exactly this distribution, this redistribution of hot spots—rather than any global change of the bands—is what drives the GGA–QSGW differences in $\sigma_{xy}$ and $\alpha_{xy}$ reported in the main text.

## S7. DENSITY OF STATES AND ORBITAL-PROJECTED BAND STRUCTURES OF THE FE$_3X$ FERROMAGNETS

Figure S7 shows the spin-resolved density of states (DOS) of the iron-based ferromagnets $\mathrm{Fe}_3X$ ($X$ = Ga, Ge, Al, Si) at the GGA and QSGW levels, with the Fe-$d$ projected DOS further resolved into $t_{2g}$ and $e_g$ components. In the $\mathrm{D0}_3$ structure ($\mathrm{Fm}\bar{3}\mathrm{m}$), the iron atoms occupy two inequivalent sublattices—the tetrahedrally coordinated Fe(8c) and the octahedrally coordinated Fe(4b), denoted $\mathrm{Fe_I}$ and $\mathrm{Fe_{II}}$ in the main text—so the projected DOS is split into Fe(8c) and Fe(4b) $t_{2g}/e_g$ states. In every case, the states around the Fermi level are dominated by the Fe $d$ orbitals, and the QSGW self-energy sharpens and shifts the $d$-derived structures relative to GGA—narrowing the occupied peaks and repositioning them to slightly deeper binding energies—thereby modifying the states near $E_{\mathrm{F}}$ that carry the Berry curvature entering $\sigma_{xy}(E)$.

To complement the DOS, Figs. S8 and S9 show the site-resolved orbital-projected (“fat-band”) band structures of $\mathrm{Fe_3Ga}$ and $\mathrm{Fe_3Al}$ at the GGA and QSGW levels, within $\pm 1$ eV of $E_{\mathrm{F}}$. In every panel, the marker color encodes the character of the Fe-$d$ states, from $e_g$ (blue) to $t_{2g}$ (red), and the marker size is proportional to the weight on each inequivalent iron sublattice, the tetrahedrally coordinated Fe(8c) and the octahedrally coordinated Fe(4b).

The bands near $E_F$ that carry the nodal web are dominated by the Fe $d$ orbitals with a mixed $t_{2g}/e_g$ character, and the QSGW self-energy narrows and shifts these $d$-derived bands relative to GGA, repositioning the near-$E_F$ crossings that generate the anomalous Hall and Nernst response.

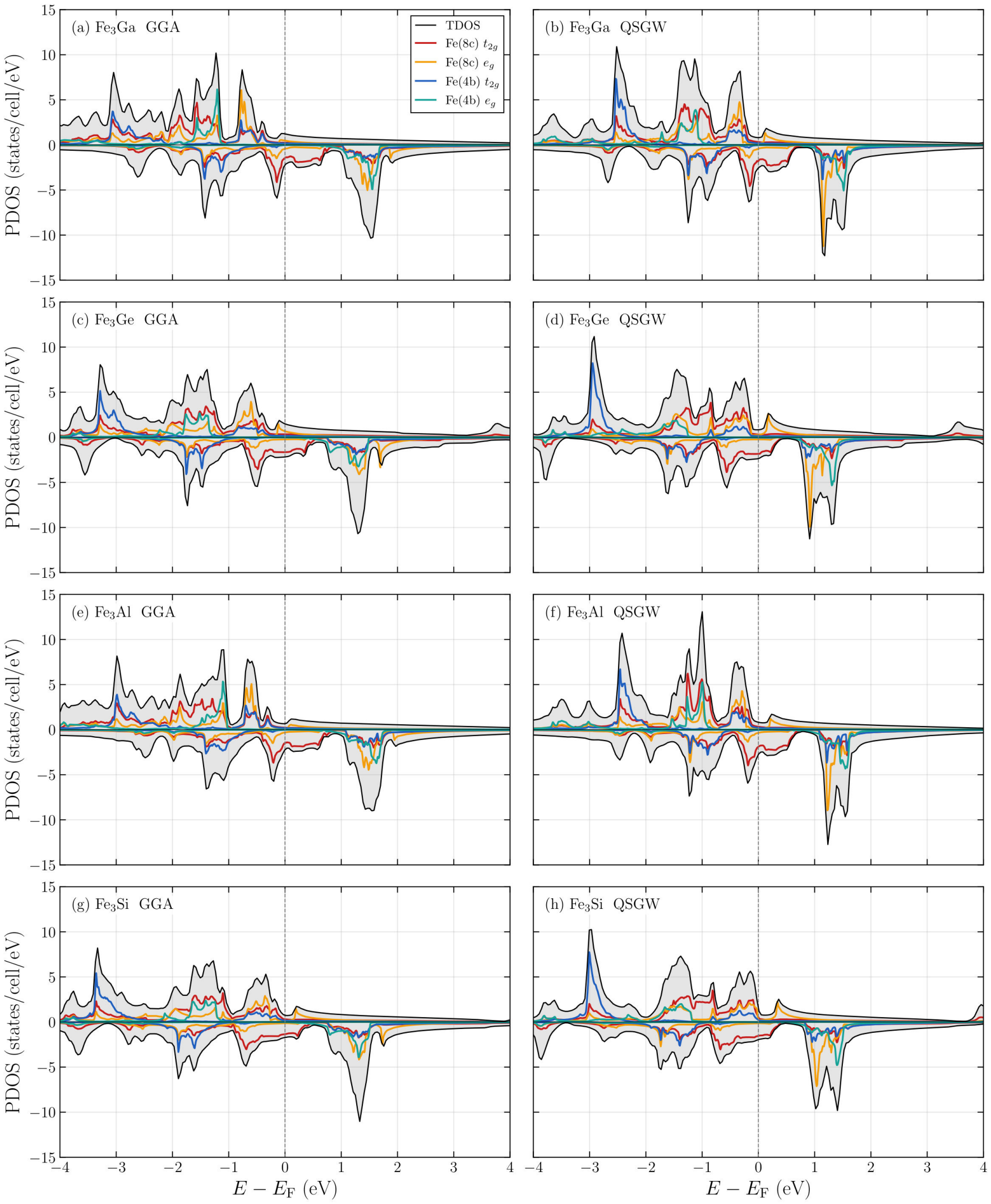


FIG. S7. Spin-resolved DOS of the $D0_3$ ferromagnets at the GGA [(a),(c),(e),(g)] and QSGW [(b),(d),(f),(h)] levels: (a),(b) $Fe_3Ga$, (c),(d) $Fe_3Ge$, (e),(f) $Fe_3Al$, and (g),(h) $Fe_3Si$. Black: total DOS. The Fe-$d$ projected DOS is resolved into Fe(8c) $t_{2g}$ (red), Fe(8c) $e_g$ (orange), Fe(4b) $t_{2g}$ (blue), and Fe(4b) $e_g$ (teal). Majority (minority) spin is positive (negative); the dashed line marks $E_F$.

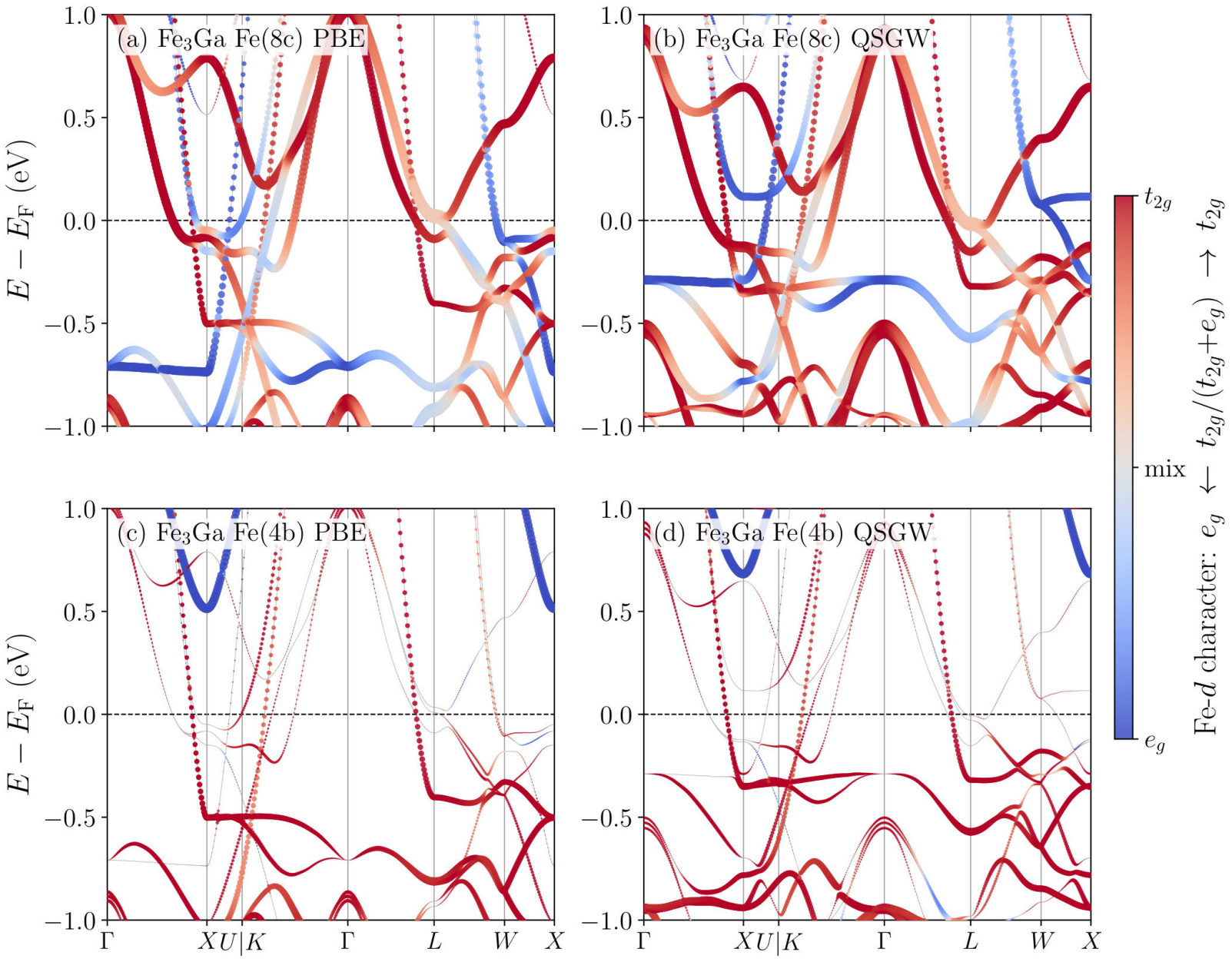


FIG. S8. Site-resolved orbital-projected band structure of $Fe_3Ga$: the marker size is proportional to the weight on the (a),(b) tetrahedrally coordinated Fe(8c) and (c),(d) octahedrally coordinated Fe(4b) sublattice, at the GGA [(a),(c)] and QSGW [(b),(d)] levels. Marker color encodes the Fe-$d$ character from $e_g$ (blue) to $t_{2g}$ (red); the horizontal dashed line marks $E_{\mathrm{F}}$.

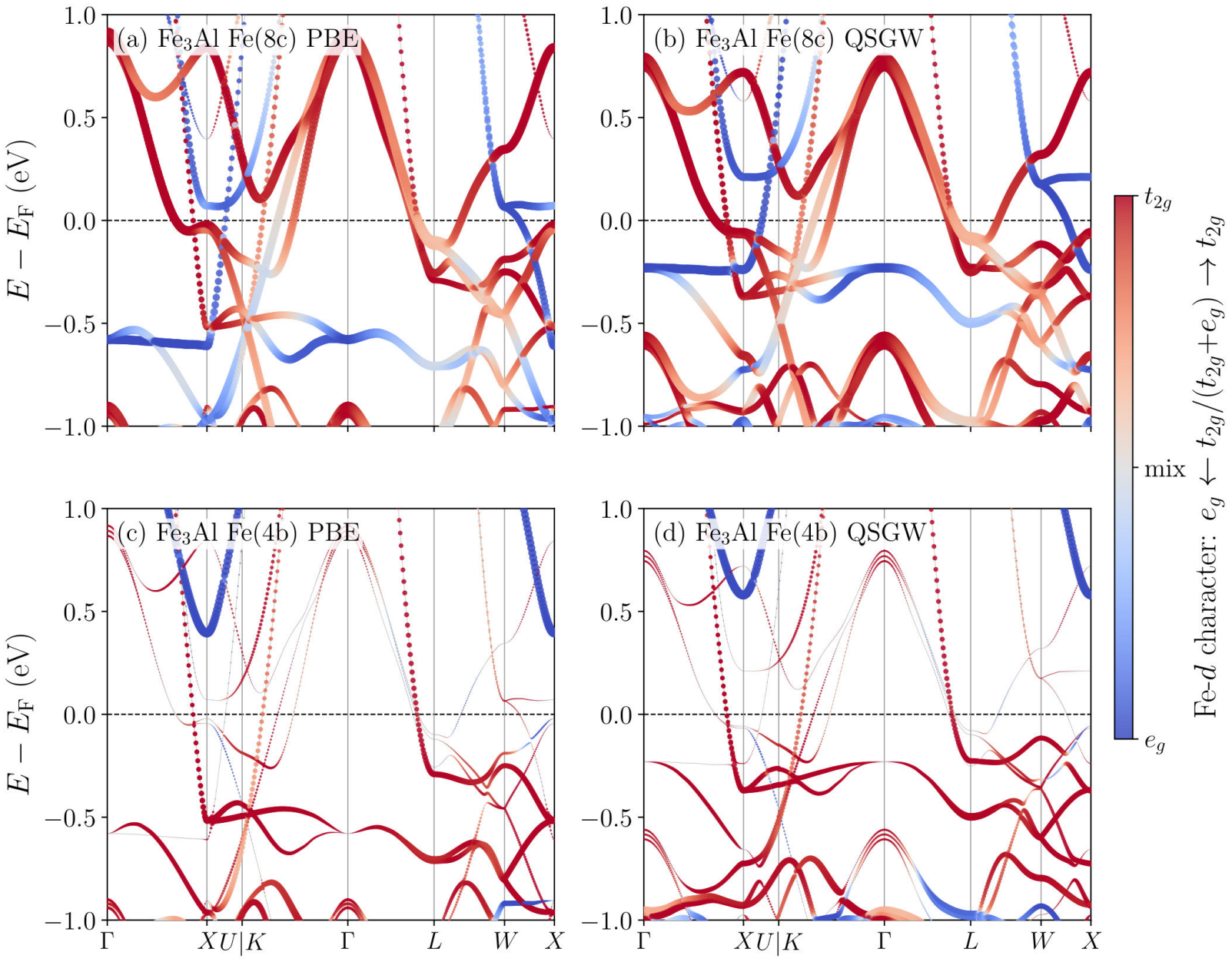


FIG. S9. Same as Fig. S8, for $Fe_3Al$.

# S8. BAND-RESOLVED BERRY CURVATURE OF $FE_3GA$ AND $FE_3AL$ ALONG THE HIGH-SYMMETRY PATH

To connect the band structures of Fig. 3 of the main text with the Berry curvature, Fig. S10 shows the GGA and QSGW bands of $Fe_3Ga$ and $Fe_3Al$ near $E_F$ together with $\Omega_{xy}(\boldsymbol{k})$ along the same high-symmetry path, evaluated with the Fermi level at $E_F$ and at $E_F - 0.1$ eV. The curvature is negligible along most of the path and is concentrated in sharp peaks where spin–orbit-gapped bands cross the chosen energy, mainly near the $L$ point and near $X$–$U$ and $W$. For $Fe_3Ga$ at $E_F$, the several GGA peaks around $L$ merge in QSGW into a single peak just before $L$, and the GGA peak near $W$ disappears; at $E_F - 0.1$ eV, where the QSGW $\sigma_{xy}(E)$ peaks, QSGW produces a strong peak just beyond $L$ on the $L$–$W$ line, several times larger than in GGA, while the negative GGA peak near $W$ is absent. For $Fe_3Al$, the dominant peak near $L$ at $E_F$ is reduced by QSGW, and at $E_F - 0.1$ eV the negative GGA peak near $W$ again disappears. These changes follow the QSGW shifts of the gapped crossings relative to the energy in question, consistent with the momentum-space analysis of Fig. 5 of the main text and Fig. S15.

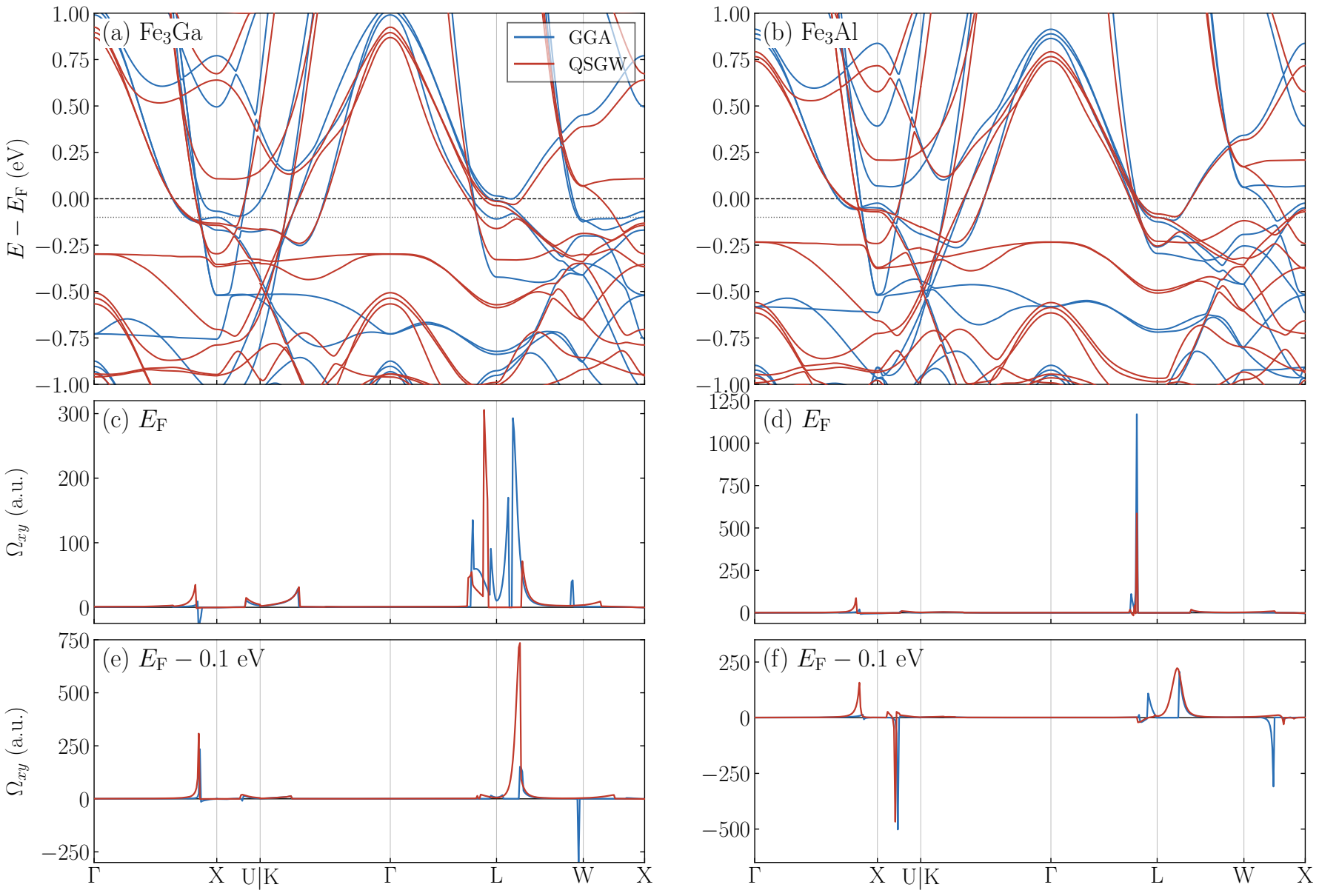


FIG. S10. Band structures and Berry curvature of $D0_3$ $Fe_3Ga$ [(a),(c),(e)] and $Fe_3Al$ [(b),(d),(f)] along the high-symmetry path, by GGA (blue) and QSGW (red). (a),(b) Band structures near $E_F$; the dashed and dotted horizontal lines mark $E_F$ and $E_F - 0.1$ eV. (c),(d) Berry curvature $\Omega_{xy}(\boldsymbol{k})$ (arbitrary units) with the Fermi level at $E_F$ and (e),(f) at $E_F - 0.1$ eV.

# S9. MAGNETIZATION-DIRECTION DEPENDENCE OF THE AHC

The main-text results are for the magnetization along [001]. To check the sensitivity to this choice, Fig. S11 compares the energy-resolved $\sigma_{xy}(E)$ of $\mathrm{Fe_3Ga}$ [(a),(b)] and $\mathrm{Fe_3Al}$ [(c),(d)] for the magnetization along [001], [110], and [111], at the GGA [(a),(c)] and QSGW [(b),(d)] levels. Away from $E_{\mathrm{F}}$, the three orientations differ appreciably, reflecting the direction dependence of which nodal-web features contribute; at $E_{\mathrm{F}}$, however, the spread among the directions is modest compared with the GGA→QSGW change, so the correlation effect emphasized in the main text is robust against the choice of magnetization axis.

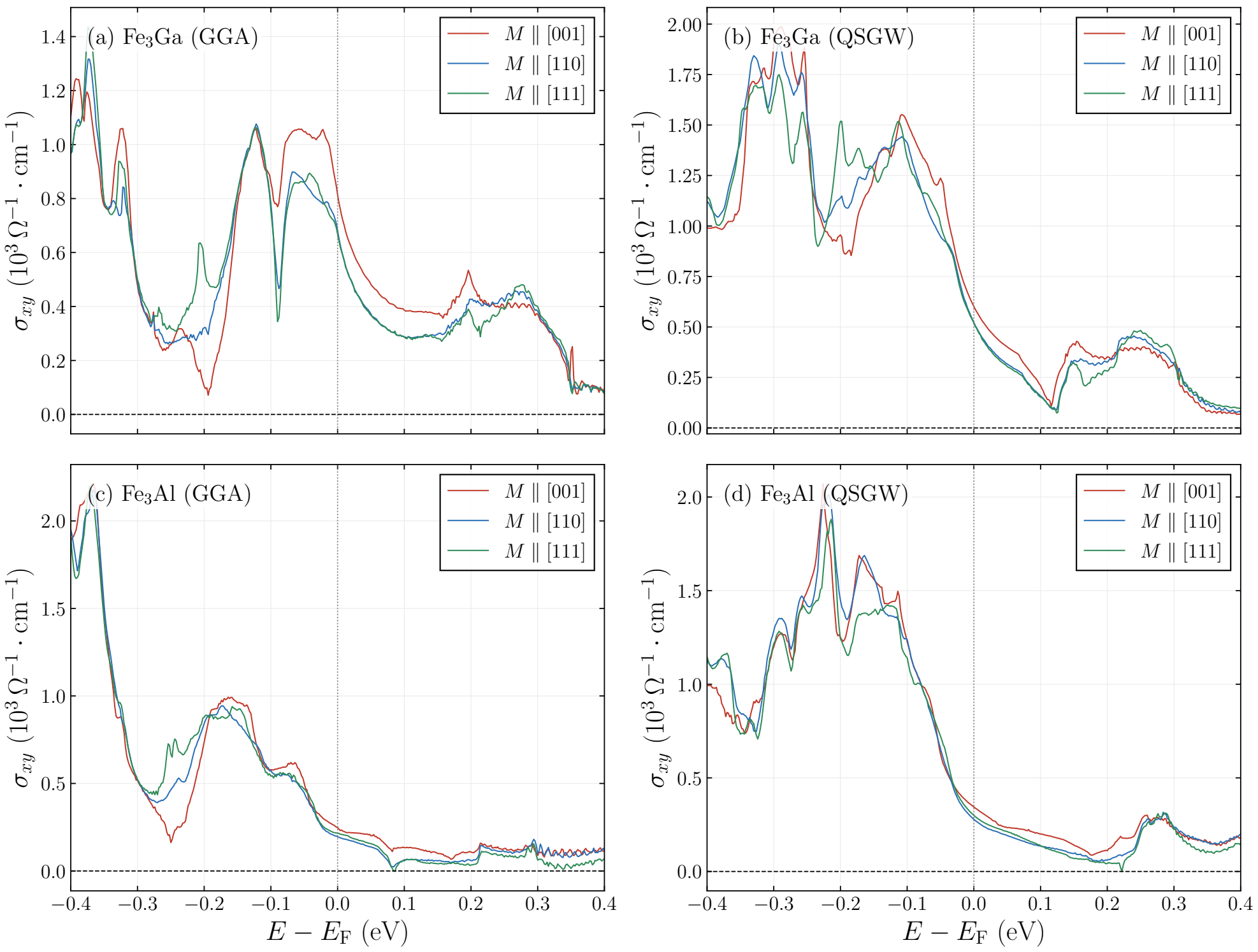


FIG. S11. Energy-resolved anomalous Hall conductivity $\sigma_{xy}(E)$ of the $\mathrm{D0_3}$ ferromagnets $\mathrm{Fe_3Ga}$ [(a),(b)] and $\mathrm{Fe_3Al}$ [(c),(d)] for the magnetization along [001] (red), [110] (blue), and [111] (green), at the GGA [(a),(c)] and QSGW [(b),(d)] levels. The vertical dotted line marks $E_{\mathrm{F}}$. The anisotropy among the three directions is modest at $E_{\mathrm{F}}$ relative to the GGA→QSGW change.

# S10. ANOMALOUS HALL AND NERNST RESPONSES OF $FE_3GE$ AND $FE_3SI$

The main text presents the energy-resolved anomalous Hall and Nernst responses of the two giant-ANE members $Fe_3Ga$ and $Fe_3Al$. For completeness, Fig. S12 gives the corresponding results for the remaining members of the series, $Fe_3Ge$ [(a)–(c)] and $Fe_3Si$ [(d)–(f)], showing for each the band structure near $E_F$, the energy-resolved AHC $\sigma_{xy}(E)$, and the energy-resolved ANC $\alpha_{xy}(E)$ at the GGA and QSGW levels. Relative to $Fe_3Ga$/$Fe_3Al$, the additional valence electron of $X$ = Ge and Si ($N_v = 28$) raises $E_F$ so that it sits above the steepest nodal-web feature of $\sigma_{xy}(E)$, which now peaks below $E_F$; the response at $E_F$ is correspondingly smaller and less sharply peaked, consistent with the Fermi-level-tuning picture of the main text. As for $Fe_3Ga$/$Fe_3Al$, the QSGW self-energy shifts these nodal-web features in energy relative to GGA and thereby modifies both $\sigma_{xy}(E_F)$ and the slope-sensitive $\alpha_{xy}$.

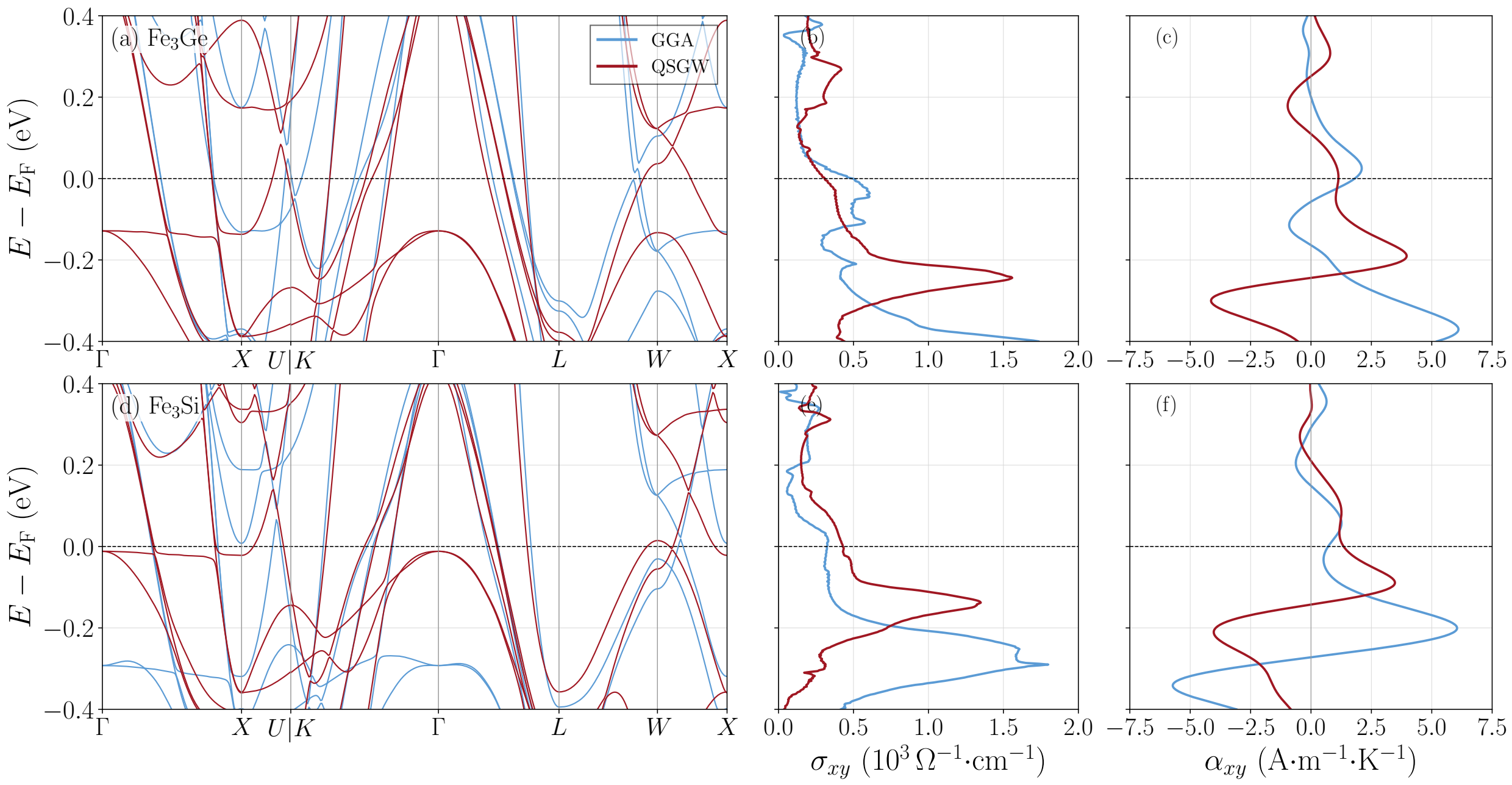



FIG. S12. Anomalous Hall and Nernst responses of the $D0_3$ ferromagnets (a)–(c) $Fe_3Ge$ and (d)–(f) $Fe_3Si$ at the GGA (blue) and QSGW (red) levels. For each compound, from left to right: band structure near $E_F$ along the high-symmetry $k$-path; the energy-resolved AHC $\sigma_{xy}(E)$ (in $10^3\ \Omega^{-1} \cdot cm^{-1}$); and the energy-resolved ANC $\alpha_{xy}(E)$ (in $A \cdot m^{-1} \cdot K^{-1}$), obtained from $\sigma_{xy}(E)$ via Eq. (5) of the main text. The horizontal dashed line marks $E_F$.

# S11. COMPARISON WITH GGA+$U$ FOR FE$_3$GA

To test whether an on-site non-local correction can mimic some effects of QSGW, we computed the AHC and ANC of $Fe_3Ga$ within GGA+$U$, applying a Hubbard $U$ of 1 and 2 eV to the Fe-3$d$ states, with otherwise the same MLO workflow as in the main text. Figure S13 compares $\sigma_{xy}(E)$ and the room-temperature ANC for GGA, GGA+$U$, and QSGW. At $E_{\mathrm{F}}$, the on-site $U$ increases $\sigma_{xy}$ monotonically with $U$, moving it further from the measured $\sim 600\ \Omega^{-1} \cdot \mathrm{cm}^{-1}$, whereas QSGW lowers it toward the measured value. At the same time, $U$ reduces the ANC $\alpha_{xy}$ at $E_{\mathrm{F}}$ below the GGA value, whereas QSGW raises it by about 60%, close to the measured magnitude. GGA+$U$ therefore moves both the AHC and the ANC away from experiment, and cannot reproduce the QSGW correction.

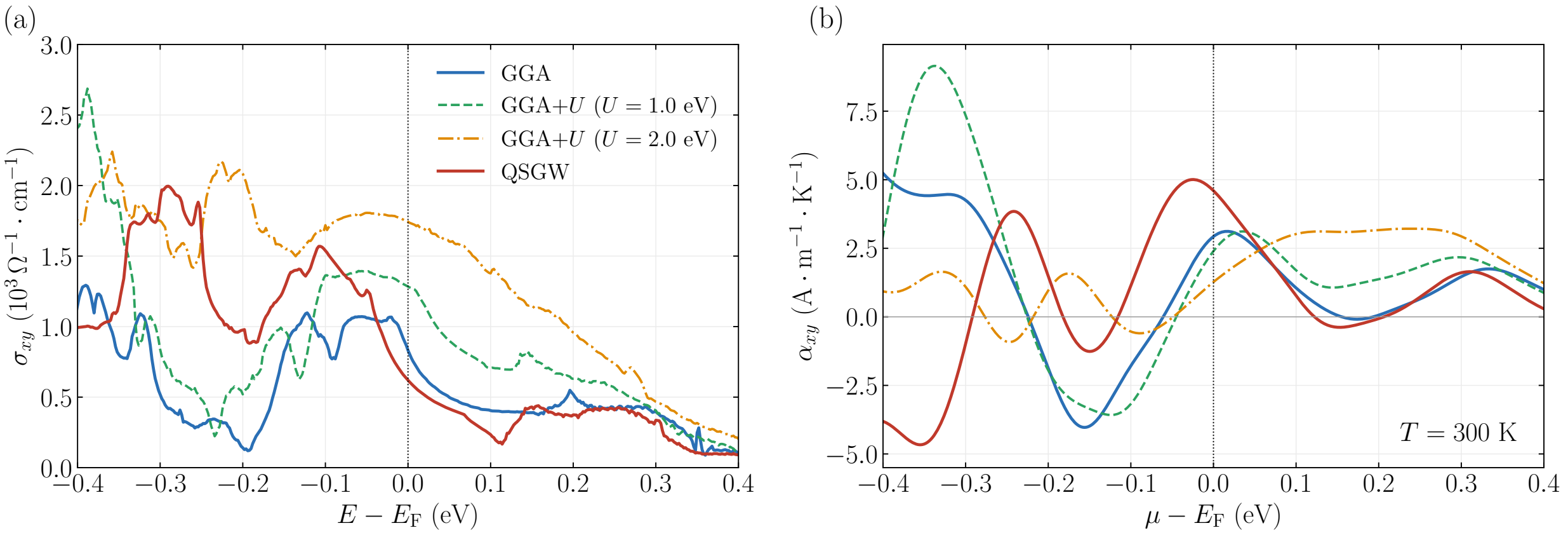


FIG. S13. (a) Energy-resolved anomalous Hall conductivity $\sigma_{xy}(E)$ and (b) anomalous Nernst conductivity $\alpha_{xy}$ at $T = 300$ K as a function of the chemical potential $\mu$ for $D0_3$ $Fe_3Ga$, computed with GGA (blue solid), GGA+$U$ with $U = 1.0$ eV (green dashed) and $U = 2.0$ eV (orange dash-dotted) on the Fe-3$d$ states, and QSGW (red solid). The vertical dotted line marks $E_{\mathrm{F}}$.

# S12. BERRY-CURVATURE SUPPRESSION AWAY FROM THE $L$ POINT

The main text shows that the QSGW self-energy reshapes the band-29 Fermi surface near the $L$ point into a filled pocket, with the Berry curvature concentrated in the spin–orbit gap between the band-28 and band-29 sheets, and notes that elsewhere in the zone the curvature is instead *reduced* by correlations. Figure S14 makes the latter explicit for two such regions, in the same style as the $L$-cube of Fig. 5 of the main text: cubes of $k$

space centered on the $W$ point [(a),(b); Fermi-surface sheets of bands 29 (cyan) and 30 (orange)] and on the $(0, 0, \frac{1}{2})$ point [(c),(d); bands 26 (cyan) and 27 (orange)], at the GGA and QSGW levels. Near $W$, a band-30 sheet crosses the region in GGA and the Berry curvature is dense and extended; under QSGW that sheet is pushed away from $E_{\mathrm{F}}$ and the curvature is strongly suppressed. At the $(0, 0, \frac{1}{2})$ point, the curvature carried by the band-26/27 crossings is likewise reduced under QSGW. Both contributions therefore diminish, leaving the reconstructed $L$-point pocket to dominate the net correlation enhancement of the response.

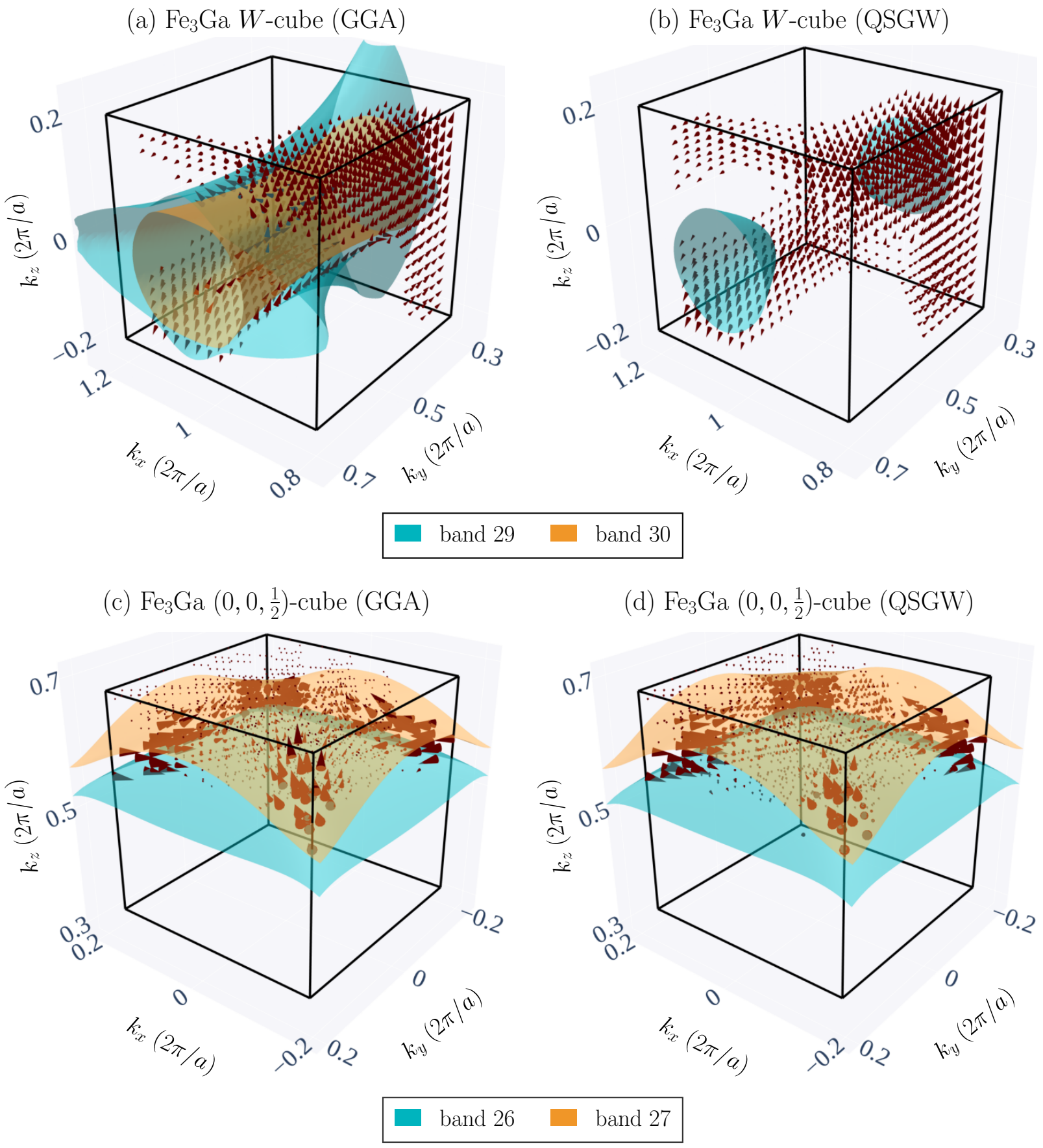


FIG. S14. Fermi surface and Berry curvature of $D0_3$ $Fe_3Ga$ in cubes of $k$ space (axes $k_x$, $k_y$, $k_z$ in units of $2\pi/a$) centered on (a),(b) the $W$ point and (c),(d) the $(0, 0, \frac{1}{2})$ point, at the (a),(c) GGA and (b),(d) QSGW levels. Colored isosurfaces are the Fermi-surface sheets of bands 29 (cyan) and 30 (orange) for the $W$-cube, and bands 26 (cyan) and 27 (orange) for the $(0, 0, \frac{1}{2})$-cube; the dark red cones show the momentum-space Berry curvature $\boldsymbol{\Omega}(\boldsymbol{k})$ of the occupied states (cone length $\propto |\boldsymbol{\Omega}|$). In contrast to the $L$ point (Fig. 5 of the main text), the QSGW self-energy *suppresses* the Berry curvature in both regions.

## S13. BERRY CURVATURE AT THE QSGW AHC PEAK ($E = E_{\mathrm{F}} - 0.1$ EV)

The QSGW $\sigma_{xy}(E)$ of $Fe_3Ga$ peaks slightly below charge neutrality, near $E = E_{\mathrm{F}} - 0.1$ eV (Fig. 3 of the main text); the steep slope at $E_{\mathrm{F}}$ that controls the ANC is the rise toward this peak. Figure S15 repeats the slices-and-$L$-cube analysis of Fig. 5 of the main text, but with the Fermi level set to $E = E_{\mathrm{F}} - 0.1$ eV: the momentum-resolved Berry curvature $\Omega_{xy}(\boldsymbol{k})$ in the $k_z = 0$ [(a),(d)] and $k_z = 1/2$ [(b),(e)] planes, and the Fermi-surface sheets (bands

26–29) with the Berry-curvature vector field in a cube centered on the $L$ point [(c),(f)], at the GGA [(a)–(c)] and QSGW [(d)–(f)] levels. This shows the $k$-resolved Berry curvature at the energy of the QSGW AHC peak, i.e. within the $\sim 0.1$ eV window below $E_{\mathrm{F}}$ whose slope drives the giant ANC.

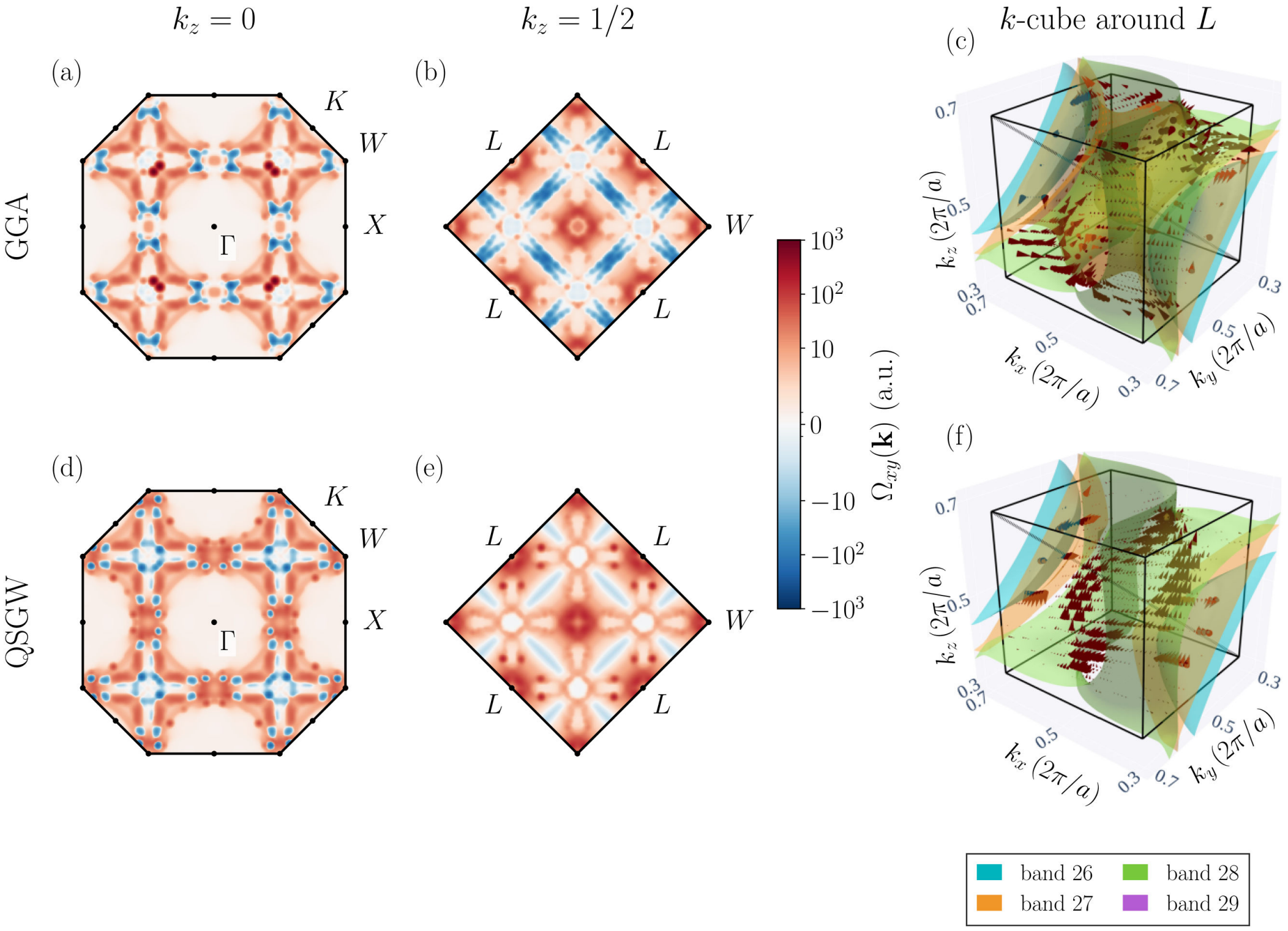


FIG. S15. Same as Fig. 5 of the main text, but with the Fermi level set to $E = E_{\mathrm{F}} - 0.1$ eV, where the QSGW $\sigma_{xy}(E)$ of $D0_3$ $Fe_3Ga$ peaks. (a),(d) Momentum-resolved Berry curvature $\Omega_{xy}(\boldsymbol{k})$ in the $k_z = 0$ plane and (b),(e) in the $k_z = 1/2$ plane (color bar in arbitrary units, red/blue for positive/negative; high-symmetry points indicated). (c),(f) Fermi-surface sheets of bands 26 (cyan), 27 (orange), 28 (green), and 29 (purple) and the Berry-curvature vector field (dark red cones) in a cube centered on the $L$ point, at the GGA [(a)–(c)] and QSGW [(d)–(f)] levels.

---



\end{document}